\pdfoutput=1
\documentclass[10pt,pra,aps,superscriptaddress,nofootinbib,twocolumn,longbibliography, sort&compress]{revtex4-1}
\usepackage[T1]{fontenc}
\usepackage{amsmath,bbm}
\usepackage{amsthm}

\usepackage{latexsym}
\usepackage{amssymb}
\usepackage{float}
\usepackage{braket}
\usepackage{quantikz}
\usepackage{tikz}
\usepackage{graphicx}           
\usepackage{textcomp}
\usepackage{color}
\usepackage{xcolor}
\usepackage{mathpazo}
\usepackage{comment}
\usepackage{enumitem}
\usepackage{multirow}
\usepackage{setspace}
\usepackage{subcaption}
\usepackage[colorlinks=true,linkcolor=blue,citecolor=magenta,urlcolor=blue]{hyperref}
\usepackage{cleveref}
\usepackage[colorlinks=true,linkcolor=blue,citecolor=magenta,urlcolor=blue]{hyperref}
\usepackage{svg}

\usepackage{natbib}
\newcommand{\be}{\begin{equation}}
\newcommand{\ee}{\end{equation}}
\newcommand{\bea}{\begin{eqnarray}}
\newcommand{\eea}{\end{eqnarray}}
\def\squareforqed{\hbox{\rlap{$\sqcap$}$\sqcup$}}
\def\qed{\ifmmode\squareforqed\else{\unskip\nobreak\hfil
\penalty50\hskip1em\null\nobreak\hfil\squareforqed
\parfillskip=0pt\finalhyphendemerits=0\endgraf}\fi}
\def\endenv{\ifmmode\;\else{\unskip\nobreak\hfil
\penalty50\hskip1em\null\nobreak\hfil\;
\parfillskip=0pt\finalhyphendemerits=0\endgraf}\fi}

\newcommand{\tr}{\text{Tr}}
\newcommand{\I}{\mathbbm{I}}

\makeatletter
\newtheorem*{rep@theorem}{\rep@title}
\newcommand{\newreptheorem}[2]{%
\newenvironment{rep#1}[1]{%
 \def\rep@title{#2 \ref{##1}}%
 \begin{rep@theorem}}%
 {\end{rep@theorem}}}
\makeatother

\newtheorem{thm}{Theorem}%[section]
\newreptheorem{thm}{Theorem}
\newtheorem{lemma}{Lemma}

\begin{document}
%%%%%%%%%%%%%%%%%%%%%%%%%%%%%%%%%%%%%%%%%%%%%%%%%%%%%%%%%%%%%%%%%%%

\title{Self-testing all two-qubit Pauli observables from fully nonlocal correlations, with applications to randomness and entanglement certification}

%%%%%%%%%%%%%%%%%%%%%%%%%%%%%%%%%%%%%%%%%%%%%%%%%%%%%%%%%%%%%%%%%%%

\author{Barnik Bhaumik}
\affiliation{School of Physics, Indian Institute of Science Education and Research Thiruvananthapuram, Kerala 695551, India}
\author{Abhijith  S}
\affiliation{School of Physics, Indian Institute of Science Education and Research Thiruvananthapuram, Kerala 695551, India}
\author{Anil Shaji}
\affiliation{School of Physics, Indian Institute of Science Education and Research Thiruvananthapuram, Kerala 695551, India}
\author{Debashis Saha}
%\email{saha@iisertvm.ac.in}
\affiliation{Department of Physics, School of Basic Sciences, Indian Institute of Technology Bhubaneswar, Odisha 752051, India}

%%%%%%%%%%%%%%%%%%%%%%%%%%%%%%%%%%%%%%%%%%%%%%%%%%%%%%%%%%%%%%%%%%%

\begin{abstract}
Self-testing allows a user to certify the quantum state and measurements inside untrusted devices from the observed input--output statistics alone. Here we show that the fully nonlocal correlations of the Peres--Mermin square self-test all fifteen two-qubit Pauli observables in a bipartite Bell scenario. We first give an alternative proof that the fully nonlocal correlations of the Peres--Mermin game self-test two maximally entangled qubit pairs together with the real Pauli observables. We then combine three Peres--Mermin squares, which share one context on each side, and show that the maximal violation of the three associated Bell inequalities also certifies every Pauli observable up to a single global complex conjugation. 
%In contrast to self-tests built from parallel CHSH tests, 
Our protocol requires only six and seven four-outcome measurements, relies solely on fully nonlocal correlations, and needs no additional measurement to align the two qubits. We then exploit this tomographically complete set of certified measurements in three applications. First, we self-test any extremal rank-one POVM on $\mathbb{C}^4$ up to complex conjugation, and certify the maximal $4$ bits of local randomness from a pair of entangled ququarts. Second, we construct non-projective measurements that certify $\log_252\approx5.70$ bits of global randomness, well beyond the $4$ bits attainable with projective measurements. Third, we show that every entangled state of local dimension four, including states admitting a local hidden-variable model, can be certified device-independently in a quantum network, with substantially fewer measurement settings than previous protocols.
\end{abstract}
\maketitle
\section{Introduction}
\label{sec:intro}
Self-testing, or device-independent certification, is the strongest known way to verify a quantum device \cite{Mayers:2003xif}. It lets a user check that a device works as promised using only the classical input--output statistics it produces, without trusting or even knowing its internal workings \cite{Supic2020selftestingof,Eisert_2020,PRXQuantum.2.010201}. Because it rests on minimal assumptions, self-testing has become a key tool for benchmarking and certifying quantum technologies, and it has attracted considerable interest in recent years. %\cite{Bardyn:2009qum,Silman:2012ugo,McKague:2014rba,Wu:2014xxw,Pal:2014qgq,Bancal:2015zit,Chaves:2015trh,Aharon:2015vtp,Wu:2016ucs,Acin:2016tnj,Coladangelo:2017yxz,Coladangelo2017,Zhang:2018dse,Goswami:2018law}. 
In its simplest form, self-testing is based on the violation of a Bell inequality \cite{PhysicsPhysiqueFizika.1.195,RevModPhys.38.447,PhysRevLett.23.880}. Two spatially separated parties each hold a black-box device, choose classical inputs and record classical outputs. Certain input--output statistics of such a Bell test can be produced only by a unique entangled state and a unique set of local measurements, up to local isometries and auxiliary degrees of freedom. Observing these statistics therefore identifies both the shared state and the measurements in a device-independent way.

Self-testing was first established for the maximal violation of the Bell-Clauser-Horne-Shimony-Holt (Bell--CHSH) inequality, which certifies a two-qubit maximally entangled state together with a pair of anticommuting qubit observables \cite{Mayers:2003xif,Bamps_2015,McKague_2012,Kaniewski_2016}. Since then, a large body of work in the bipartite scenario has developed self-tests for a wide range of entangled states \cite{Coladangelo:2017yxz,Coladangelo2017,Wu:2016ucs,Zhang:2018dse,Sarkar_2021,Kaniewski2019maximalnonlocality, Volcic2024constantsizedself,Fu2022constantsized,PhysRevApplied.19.034038} and local measurements \cite{Chen2024,PhysRevLett.132.140201,Bowles2018PRA,Bowles2018PRL,Andersson_2017}. Self-testing of measurements is subtler and has attracted comparatively less attention. Correlations are invariant under complex conjugation of the state and all measurements, so measurements that cannot be written with real entries in the Schmidt basis of the state, such as the Pauli observable $Y$, can only be certified up to complex conjugation.

This work aims at an efficient protocol for self-testing all two-qubit Pauli observables. These observables underpin a wide range of quantum information processing tasks. They are the basic ingredients of Bell-state measurements, which are central to teleportation, entanglement swapping and quantum networks \cite{PhysRevLett.71.4287,PhysRevLett.121.250507}. In quantum computation, they appear in quantum error correction \cite{PhysRevA.52.R2493}, measurement-based quantum computation \cite{LEUNG2004}, graph-state verification \cite{PhysRevA.110.012606}, benchmarking of quantum processors \cite{Erhard2019} and classical-shadow estimation \cite{Ippoliti2024}. Moreover, they form a natural tomographically complete set of measurements on $\mathbb{C}^2\otimes\mathbb{C}^2$ \cite{PhysRevA.64.052312}. A self-test of all two-qubit Pauli observables therefore provides a device-independent foundation for many of these applications, as we illustrate in the second part of this work.

To address this, we use the correlations of the Peres--Mermin (PM) square \cite{PERES1990107,PhysRevLett.65.3373}. The PM square is one of the simplest state-independent proofs of quantum contextuality \cite{RevModPhys.94.045007}. In its bipartite form, the magic-square game, it gives rise to fully nonlocal correlations \cite{aravind2004quantum,Cabello_prl_2001,PhysRevA.85.032107}, and it plays an important role in quantum computation and information processing \cite{Kelleher2024,PhysRevLett.131.080801,Ureta_pra,Qu2021,Saha_2019,Gupta_prl}. 
%Self-testing protocols based on the PM square have been proposed before \cite{Coladangelo2017}. These certify two maximally entangled qubit pairs together with the real Pauli observables $X$ and $Z$ on each qubit, but not the observables involving $Y$.
We first give an alternative proof of the self-testing of the PM square from its fully nonlocal correlations, using the Bell inequality introduced in \cite{PhysRevA.85.032107}. A correlation is called perfect if its value equals the algebraic maximum of the Bell expression, which exceeds the local bound; such correlations are fully nonlocal. Every round of the test is then won with certainty, so the self-testing conditions take the form of perfect correlations. We then combine three PM squares that share one context on each side, and show that the maximal violation of the three corresponding Bell inequalities self-tests all fifteen two-qubit Pauli observables. This holds up to a single, global complex conjugation, which is the unavoidable ambiguity in any self-test of complex measurements.

Pauli observables have previously been self-tested by performing the Bell--CHSH-based self-test of the three single-qubit Pauli observables in parallel \cite{Bowles2018PRA}. For two qubits, that approach requires $9$ measurement settings for one party and $37$ for the other: $36$ settings for the parallel test plus an additional Bell-state measurement that aligns the conjugation ambiguities of the two qubits. In our protocol, Alice and Bob need only $6$ and $7$ four-outcome measurements, respectively. All self-testing correlations are fully nonlocal, and the alignment of the two qubits follows directly from the structure of the PM squares, without any extra measurement.

The self-testing of all two-qubit Pauli observables has several applications, which we develop in the rest of this work. First, since these observables are tomographically complete, we show that they can be used to self-test any extremal rank-one POVM on $\mathbb{C}^4$ \cite{D'Ariano_2005}, up to complex conjugation. Second, we use this to certify the maximal amount of $4$ bits of local randomness from a pair of maximally entangled ququarts, by means of a symmetric informationally complete POVM \cite{Filippov_2010,Renes_2004,PhysRevLett.108.100402,PhysRevA.93.040102,Farkas_2026,farkas2026maximalglobaldeviceindependentrandomness,perito2026bellinequalitiestailoredoptimal}. Third, we show an example where we construct a pair of measurements, with $4$ and $13$ outcomes for Alice and Bob respectively. This allows the certification of $\log_252\approx5.70$ bits of global randomness. This exceeds the $2\log_2 4 = 4$ bits attainable with projective measurements on two ququarts, and is, to the best of our knowledge, the largest amount of global randomness certified so far from a pair of entangled ququarts. Finally, we show that our self-test enables the device-independent certification of every entangled state of local dimension four in a quantum network \cite{Bowles2018PRL}. This includes states that admit a local hidden-variable model in the standard Bell scenario \cite{PhysRevA.40.4277}. Compared with the protocol of \cite{Bowles2018PRA}, our scheme requires substantially fewer measurement settings ($6$ and $7+1$ instead of $9$ and $36+2$), relies only on fully nonlocal correlations, and needs no additional alignment measurements.

The paper is organized as follows. The following section, Sec.~\ref{sec:results} presents our results. In Sec.~\ref{sec:PM}, we present the self-testing of the PM square from its perfect correlations. In Sec.~\ref{sec:Pauli}, we extend it to all two-qubit Pauli observables. Sec.~\ref{sec:POVM} is devoted to the self-testing of extremal POVMs, and Sec.~\ref{sec:randomness} to the certification of local and global randomness. An application to quantum key distribution is discussed in Sec.~\ref{sec:QKD}. In Sec.~\ref{sec:DIEW-main}, we present the device-independent certification of all entangled states of local dimension four in a network. We conclude in Sec.~\ref{sec:conclusion}.

\section{Results} \label{sec:results}
Before stating the problem, we briefly review the concept of self-testing. An exact self-test provides a rigorous device-independent (DI) certification of quantum devices, up to some appropriate equivalences, provided that the maximal violation of a Bell inequality is observed. Let us consider a bipartite game consisting of players conventionally named Alice and Bob, who
share a state $\ket{\psi_{AB}}\in\mathcal{H}_A\otimes\mathcal{H}_B$ and, upon
receiving inputs $x$ and $y$, measure the observables $\mathcal{A}^{(x)}$ and
$\mathcal{B}^{(y)}$, respectively. We assume that the dimensions of $\mathcal{H}_A$ and $\mathcal{H}_B$ are finite but unknown. Since only the correlations are observed, the state and measurements can be identified only up to three equivalences. First, the correlations, and hence the Bell violation, are unchanged under local unitaries $U_A$ and $U_B$, which map the state to $(U_A\otimes U_B)\ket{\psi_{AB}}$ and the observables to $U_A\mathcal{A}^{(x)}U_A^\dagger$ and $U_B\mathcal{B}^{(y)}U_B^\dagger$. Second, the correlations remain unchanged in the presence of auxiliary systems on which measurements act trivially. Third, the correlations remain unchanged under the simultaneous complex conjugation of measurement observables and the state in a fixed basis.
\begin{table}[H]
\centering
\[
\begin{array}{|c|c|c|c|}
\hline
\mathbbm{I}\otimes Z\otimes\mathbbm{I}
&
X\otimes\mathbbm{I}\otimes\mathbbm{I}
&
X\otimes Z\otimes\mathbbm{I}
&
\mathbbm{I}
\\ \hline

Z\otimes\mathbbm{I}\otimes\mathbbm{I}
&
\mathbbm{I}\otimes X\otimes\mathbbm{I}
&
Z\otimes X\otimes\mathbbm{I}
&
\mathbbm{I}
\\ \hline

Z\otimes Z\otimes\mathbbm{I}
&
X\otimes X\otimes\mathbbm{I}
&
Y\otimes Y\otimes\mathbbm{I}
&
-\mathbbm{I}
\\ \hline

\mathbbm{I}
&
\mathbbm{I}
&
\mathbbm{I}
&
\prod
\\ \hline
\end{array}
\]\caption{This Peres--Mermin square shows nine observables. The three observables
in each row and each column commute and are therefore jointly measurable; each such set forms a measurement context. There are six such contexts and each observable lies in two different contexts. For each observable, the first two tensor
factors are qubits, and the third is an auxiliary system of unknown dimension on which all observables act trivially, in line with the second self-testing equivalence. The last row and column give the product
of the observables in each column and row. In every context the product of the observables equals $\mathbbm{I}$, with the exception of the third row, where the product is $-\mathbbm{I}$.}\label{tab:pm_square}
\end{table}
Our strategy is to self-test three PM squares that together contain all fifteen nontrivial two-qubit Pauli observables. The square in Table~\ref{tab:pm_square} contains only real observables and, together with the identity, spans only ten of the sixteen dimensions of the operator space. The six Paulis it misses, $Y\otimes\mathbbm{I}$, $\mathbbm{I}\otimes Y$, $X\otimes Y$, $Y\otimes X$, $Z\otimes Y$ and $Y\otimes Z$, each contain exactly one $Y$ and appear in the two further squares introduced in Sec.~\ref{sec:Pauli}. To self-test each square, we use a bipartite game in which Alice and Bob perform uncharacterized measurements on a shared system. The game is based on the Peres--Mermin (PM) square~\cite{PhysRevLett.65.3373, Peres1991}, a state-independent proof of the Kochen--Specker theorem~\cite{Koc,RevModPhys.94.045007} and one of the most elegant demonstrations of contextuality. Cast as a two-player game, it yields a Bell inequality that is maximally violated in quantum mechanics.

\emph{PM square---} The PM square is a paradigmatic construction in the study of quantum contextuality. Contextuality refers to the fact that the outcome assigned to a measurement cannot, in general, be regarded as an intrinsic property independent of the set of compatible measurements performed alongside it, and hence must depend on the measurement context. The PM square consists of nine dichotomic observables (the outcomes are denoted as $\pm 1$) arranged in a square as shown in Table \ref{tab:pm_square}. The three observables in a row or column are mutually commuting and form a context, i.e., they can be jointly measured.

In a classical model, each of the measurement outcomes of the nine observables does not depend on the context in which they are measured. Such a value assignment is said to be noncontextual. Quantum mechanics shows that it is impossible to assign the outcomes $\pm 1$ to the observables independently of the context. We now show that the perfect correlations (which are fully nonlocal) of the PM game self-test the state and measurements.

\subsection{Self-testing PM square from fully nonlocal correlations} \label{sec:PM}
As previously mentioned, we consider the bipartite Bell-type scenario involving two spatially separated parties, Alice and Bob, who probe an unknown bipartite state defined on the tensor product Hilbert space $\mathcal{H}_A\otimes \mathcal{H}_B$ with observables corresponding to measurement settings $x,y\in\{1,2,3\}$. For each choice of inputs $x$ ($y$), Alice (Bob) performs a four-outcome measurement $\{\mathcal{A}^{(x)}_{a_1,a_2}\}$ ($\{\mathcal{B}^{(y)}_{b_1,b_2}\}$) whose outcome is labelled by two bits $a_{1},a_2$ ($b_{1},b_2$) $\in\{\pm1\}$. Since the dimension is unrestricted, by Naimark's dilation theorem, we may take all measurements to be projective without loss of generality. Consequently, for each such measurement, we can construct mutually commuting dichotomic observables $\mathcal{A}_k^{(x)}$ ($\mathcal{B}_k^{(y)}$) acting on $\mathcal{H}_A$ ($\mathcal{H}_B$), where $k\in\{1,2,3,4\}$. Let us define an outcome function $f_k(a_1,a_2)$ such that $\mathcal{A}_k^{(x)}=\sum_{a_1,a_2} f_k(a_1,a_2)\,\mathcal{A}^{(x)}_{a_1a_2}$ where 
\begin{equation}\label{outcome_func}
f_k(a_1,a_2)=
\begin{cases}
a_1, & k=1,\\
a_2, & k=2,\\
a_1a_2, & k=3,\\
-a_1a_2, & k=4.
\end{cases}
\end{equation}
Similarly, introducing an outcome function $f_k(b_1,b_2)$, we can define the operator $\mathcal{B}_k^{(y)}$. We now consider the Bell operator $\mathcal{M}$ associated with a linear combination of such observables as
\begin{equation} \label{bell operator}
\begin{split}
\mathcal{M}= \mathcal{A}_1^{(1)}\otimes\mathcal{B}_1^{(1)}+\mathcal{A}_2^{(1)}\otimes\mathcal{B}_1^{(2)}+\mathcal{A}_1^{(2)}\otimes\mathcal{B}_2^{(1)}&\\ +\mathcal{A}_2^{(2)}\otimes\mathcal{B}_2^{(2)}+\mathcal{A}_3^{(1)}\otimes\mathcal{B}_1^{(3)}+\mathcal{A}_3^{(2)}\otimes\mathcal{B}_2^{(3)}& \\
+\mathcal{A}_1^{(3)}\otimes\mathcal{B}_3^{(1)}+\mathcal{A}_2^{(3)}\otimes\mathcal{B}_3^{(2)}+\mathcal{A}_4^{(3)}\otimes\mathcal{B}_3^{(3)}.
\end{split}   
\end{equation}
The Bell parameter is defined as $\beta_1=\langle\mathcal{M}\rangle$ where $\langle\mathcal{M}\rangle$ denotes the expectation value of the operator $\mathcal{M}$. Its maximum quantum value $\beta_{1Q}$ serves as the figure of merit for self-testing. Our main aim  would be to prove that if $\beta_{1Q}=9$, then the observables on each side of Alice and Bob satisfy the relations of a Peres--Mermin square, i.e.,
\[
\resizebox{\columnwidth}{!}{$
\begin{array}{c|ccc|c}
 & y=1 & y=2 & y=3 & \\
\hline
x=1 & \mathcal{A}_1^{(1)} & \mathcal{A}_2^{(1)} & \mathcal{A}_3^{(1)} & \mathbbm{I} \\
x=2 & \mathcal{A}_1^{(2)} & \mathcal{A}_2^{(2)} & \mathcal{A}_3^{(2)} & \mathbbm{I} \\
x=3 & \mathcal{A}_1^{(3)} & \mathcal{A}_2^{(3)} & \mathcal{A}_4^{(3)} & -\mathbbm{I} \\
\hline
 & \mathbbm{I} & \mathbbm{I} & \mathbbm{I} & \prod
\end{array}
\qquad
\begin{array}{c|ccc|c}
 & y=1 & y=2 & y=3 &  \\
\hline
x=1 & \mathcal{B}_1^{(1)} & \mathcal{B}_1^{(2)} & \mathcal{B}_1^{(3)} & \mathbbm{I} \\
x=2 & \mathcal{B}_2^{(1)} & \mathcal{B}_2^{(2)} & \mathcal{B}_2^{(3)} & \mathbbm{I} \\
x=3 & \mathcal{B}_3^{(1)} & \mathcal{B}_3^{(2)} & \mathcal{B}_3^{(3)} & -\mathbbm{I} \\
\hline
 & \mathbbm{I} & \mathbbm{I} & \mathbbm{I} & \prod
\end{array}
$}.
\]
Only two of the three mutually commuting operators in each column or row are independent; the third is fixed by the other two. Since $\mathcal{M}$ is a sum of nine terms, each bounded in magnitude by one, its maximum value is $9$. This value cannot be attained by any local hidden-variable model. Such a model would assign definite outcomes to all the nine cells in the square and $\beta_{1Q}=9$ forces the Alice's and Bob's observables to agree in each cell, so that the product of all row product is $-1$ while the product of all column wise product is $+1$. At least,  one cell must disagree giving
$\beta_1^{\mathrm{LHV}}\leq 7$ \cite{PhysRevA.85.032107}.
The following theorem establishes that any strategy achieving the value $\beta_{1Q}=9$ is equivalent, up to the three equivalences above, to the ideal strategy of Table~\ref{tab:pm_square}. For an explicit proof of the theorem refer to Appendix \ref{AppendixA}.
\begin{thm}\label{theorem1}
If the Bell parameter $\beta_1$, with $\mathcal{M}$ as in \eqref{bell operator}, attains the maximal quantum value $\beta_{1Q}=9$ then there exist local unitaries $U_A$ and $U_B$ such that
\begin{equation}
(U_A\otimes U_B)\ket{\psi_{AB}}=\ket{\psi'_{AB}}\otimes \ket{\mathrm{aux}}
\end{equation} 
where $\ket{\psi'_{AB}}$ is equivalent to a pair of two-qubit maximally entangled states (two Bell pairs), in $\mathbb{C}^4\otimes\mathbb{C}^4$, $\frac{1}{\sqrt{2}}[\ket{00}_{12}+\ket{11}_{12}]\otimes\frac{1}{\sqrt{2}}[\ket{00}_{34}+\ket{11}_{34}]$ where Alice (Bob) holds subsystems $1,3(2,4)$. Furthermore, the observables are mapped to operators that satisfy the algebraic relations of a Peres--Mermin square and there exist the same unitaries ${U}_A$ and ${U}_B$ on Alice's and Bob's side respectively such that the observables $\mathcal{A}_k^{(x)}$ and $\mathcal{B}_k^{(y)}$ in cell $(x,y)$ of Alice’s and Bob’s squares map to the entries in the same cell of Table~\ref{tab:pm_square}. The table’s third tensor factor is the auxiliary system.
\end{thm}
This not only certifies that the shared state is equivalent to two Bell pairs in $\mathbb{C}^4 \otimes \mathbb{C}^4$, but also that the observables corresponding to the Peres--Mermin construction are mapped, up to local unitaries, to the appropriate two-qubit Pauli operators. The above theorem will be essential for extending the self-testing argument to the remaining Pauli observables.
%\vspace{-0.8cm}
\subsection{Self-testing all two-qubit Pauli observables}\label{sec:Pauli}
We now certify the remaining observables so as to generate the full set of tensor product Pauli operators $\{\sigma_i \otimes \sigma_j\}_{\sigma_i,\sigma_j\in {\mathbbm{I},X,Y,Z}}$ which form a basis for the space of Hermitian operators acting on $\mathbb{C}^2\otimes\mathbb{C}^2$ and hence, their certification establishes a tomographically complete set of measurements. We extend the scenario by adding two inputs for each party and consequently, allowing Alice and Bob to choose measurement settings $x \in \{3,4,5\}$ and $y \in \{1,4,5\}$, respectively. For every such input, Alice and Bob again implement mutually commuting dichotomic observables $\mathcal{A}_k^{(x)}$ and $\mathcal{B}_{k}^{(y)}$ respectively, where $k\in\{1,2,3,4\}$. Analogously to the previous construction, we define the second Bell operator $\mathcal{N}$ where
\begin{equation}\label{bell operator2}
\begin{split}
\mathcal{N}= -\mathcal{A}_3^{(4)}\otimes\mathcal{B}_1^{(4)}+\mathcal{A}_1^{(4)}\otimes\mathcal{B}_1^{(1)}-\mathcal{A}_3^{(5)}\otimes\mathcal{B}_2^{(4)}&\\ +\mathcal{A}_1^{(5)}\otimes\mathcal{B}_2^{(1)}-\mathcal{A}_2^{(4)}\otimes\mathcal{B}_1^{(5)}-\mathcal{A}_2^{(5)}\otimes\mathcal{B}_2^{(5)}& \\
+\mathcal{A}_4^{(3)}\otimes\mathcal{B}_3^{(4)}+\mathcal{A}_1^{(3)}\otimes\mathcal{B}_3^{(1)}+\mathcal{A}_2^{(3)}\otimes\mathcal{B}_3^{(5)}.
\end{split}   
\end{equation}
The maximum value that $\beta_2=\langle\mathcal{N}\rangle$ is $\beta_{2Q}=9$, and, as before, achieving it certifies that the local observables of Alice and Bob satisfy the relations defining a Peres--Mermin square.  The only difference is that the terms with a negative coefficient must obtain the value of -1 to attain the maximum value, $\beta_{2Q}$. The argument of Appendix~\ref{AppendixA} remains unchanged, with the two outcome labels interchanged for those terms. Perfect anticorrelation constrains Bob's $+1$ outcome to be supported on Alice's $-1$ outcome rather than on her $+1$ outcome, while the supports of the conditional states remain mutually orthogonal, so the relations among them are the same as before. Moreover, since exactly two of Bob's three observables for each of the inputs $y=4$ and $y=5$ come from terms carrying a negative coefficient, these signs cancel pairwise in each context product, and the Peres--Mermin relations are recovered in the same form. Having already certified the first Peres--Mermin square, we now construct
the second square by retaining one common input on Alice’s side and one on Bob’s side, so that a row and a column coincide with the previously self-tested operators i.e., 
\[
\resizebox{\columnwidth}{!}{$
\begin{array}{c|ccc|c}
 & y=4 & y=1 & y=5 \\
\hline
x=4 & \mathcal{A}_3^{(4)} & \mathcal{A}_1^{(4)} & \mathcal{A}_2^{(4)} & \mathbbm{I} \\
x=5 & \mathcal{A}_3^{(5)} & \mathcal{A}_1^{(5)} & \mathcal{A}_2^{(5)} & \mathbbm{I} \\
x=3 & \mathcal{A}_4^{(3)} & \mathcal{A}_1^{(3)} & \mathcal{A}_2^{(3)}& -\mathbbm{I}  \\
\hline
 & \mathbbm{I} & \mathbbm{I} & \mathbbm{I} & \prod
\end{array}
\qquad
\begin{array}{c|ccc|c}
 & y=4 & y=1 & y=5 &  \\
\hline
x=4 & \mathcal{B}_1^{(4)} & \mathcal{B}_1^{(1)} & \mathcal{B}_1^{(5)} & \mathbbm{I} \\
x=5 & \mathcal{B}_2^{(4)} & \mathcal{B}_2^{(1)} & \mathcal{B}_2^{(5)} & \mathbbm{I} \\
x=3 & \mathcal{B}_3^{(4)} &\mathcal{B}_3^{(1)} & \mathcal{B}_3^{(5)} & -\mathbbm{I} \\
\hline
 & \mathbbm{I} & \mathbbm{I} & \mathbbm{I} & \prod
\end{array}
$}.
\]
Moreover, we have already certified the observables corresponding to
Alice’s input $x=3$ and Bob's input $y=1$ and the observables $\mathcal{A}_1^{(3)}$ and $\mathcal{B}_3^{(1)}$ are locally unitarily equivalent to ${Z}\otimes{Z}\otimes \mathbbm{I}$. Similarly, $\mathcal{A}_4^{(3)}$, $\mathcal{A}_2^{(3)}$, $\mathcal{B}_1^{(1)}$ and $\mathcal{B}_2^{(1)}$ are locally unitarily equivalent to $Y\otimes Y\otimes\mathbbm{I}$, $X\otimes X\otimes\mathbbm{I}$, $\mathbbm{I}\otimes Z \otimes \mathbbm{I}$ and $Z \otimes \mathbbm{I} \otimes \mathbbm{I}$ respectively. Hence, we obtain the following Peres--Mermin squares for Alice and Bob as shown below.
\[
\resizebox{0.8\columnwidth}{!}{$
\begin{array}{c|ccc|c}
 & y=4 & y=1 & y=5 & \\ \hline
x=4 &
\mathcal{A}_3^{(4)} &
\mathcal{A}_1^{(4)} &
\mathcal{A}_2^{(4)} &
\mathbbm{I} \\[1mm]

x=5 &
\mathcal{A}_3^{(5)} &
\mathcal{A}_1^{(5)} &
\mathcal{A}_2^{(5)} &
\mathbbm{I} \\[1mm]

x=3 &
Y\otimes Y\otimes\mathbbm{I} &
Z\otimes Z\otimes\mathbbm{I} &
X \otimes X\otimes\mathbbm{I} &
-\mathbbm{I} \\ \hline

& \mathbbm{I} & \mathbbm{I} & \mathbbm{I} & \prod
\end{array}$}
\]
\[
\resizebox{0.7\columnwidth}{!}{$
\begin{array}{c|ccc|c}
 & y=4 & y=1 & y=5 & \\ \hline
x=4 &
\mathcal{B}_1^{(4)} &
\mathbbm{I}\otimes Z\otimes\mathbbm{I} &
\mathcal{B}_1^{(5)} &
\mathbbm{I} \\[1mm]

x=5 &
\mathcal{B}_2^{(4)} &
Z\otimes\mathbbm{I}\otimes\mathbbm{I} &
\mathcal{B}_2^{(5)} &
\mathbbm{I} \\[1mm]

x=3 &
\mathcal{B}_3^{(4)} &
Z\otimes Z\otimes\mathbbm{I} &
\mathcal{B}_3^{(5)} &
-\mathbbm{I} \\ \hline

& \mathbbm{I} & \mathbbm{I} & \mathbbm{I} & \prod
\end{array}$}
\]
We now introduce one additional input for Alice, ($x=6$) and two for Bob, ($y=6,7$), so that Alice chooses $x\in\{2,4,6\}$ and Bob $y\in\{1,6,7\}$. Satisfying the properties of a Peres--Mermin square, Alice and Bob implement mutually commuting dichotomic observables, denoted by $\mathcal{A}_k^{(x)}$ and $\mathcal{B}_{k}^{(y)}$, with the outcome functions of the Table \ref{tab:assignment}. We then define a third Bell operator $\mathcal{O}$, which is denoted as
\begin{equation}\label{bell operator3}
\begin{split}
\mathcal{O}= \mathcal{A}_2^{(2)}\otimes\mathcal{B}_2^{(6)}+\mathcal{A}_1^{(2)}\otimes\mathcal{B}_2^{(1)}-\mathcal{A}_3^{(4)}\otimes\mathcal{B}_1^{(6)}&
\\ +\mathcal{A}_1^{(4)}\otimes\mathcal{B}_1^{(1)}+\mathcal{A}_3^{(2)}\otimes\mathcal{B}_2^{(7)}-\mathcal{A}_2^{(4)}\otimes\mathcal{B}_1^{(7)}& \\
-\mathcal{A}_2^{(6)}\otimes\mathcal{B}_3^{(6)}+\mathcal{A}_1^{(6)}\otimes\mathcal{B}_3^{(1)}-\mathcal{A}_3^{(6)}\otimes\mathcal{B}_4^{(7)}.
\end{split}   
\end{equation}
The expectation value of $\mathcal{O}$ is denoted as $\beta_{3}$ and by similar reasoning, achieving its maximum value, i.e., $\beta_{3Q}=9$, again certifies that the observables on both sides of Alice and Bob must satisfy the relations of a Peres--Mermin square as shown below. This argument is same as that of $\mathcal{N}$.
\[
\resizebox{\columnwidth}{!}{$
\begin{array}{c|ccc|c}
 & y=6 & y=1 & y=7 \\
\hline
x=2 & \mathcal{A}_2^{(2)} & \mathcal{A}_1^{(2)} & \mathcal{A}_3^{(2)} & \mathbbm{I} \\
x=4 & \mathcal{A}_3^{(4)} & \mathcal{A}_1^{(4)} & \mathcal{A}_2^{(4)} & \mathbbm{I} \\
x=6 & \mathcal{A}_2^{(6)} & \mathcal{A}_1^{(6)} & \mathcal{A}_3^{(6)}& \mathbbm{I}  \\
\hline
 & \mathbbm{I} & \mathbbm{I} & -\mathbbm{I} & \prod
\end{array}
\qquad
\begin{array}{c|ccc|c}
 & y=6 & y=1 & y=7 &  \\
\hline
x=2 & \mathcal{B}_2^{(6)} & \mathcal{B}_2^{(1)} & \mathcal{B}_2^{(7)} & \mathbbm{I} \\
x=4 & \mathcal{B}_1^{(6)} & \mathcal{B}_1^{(1)} & \mathcal{B}_1^{(7)} & \mathbbm{I} \\
x=6 & \mathcal{B}_3^{(6)} &\mathcal{B}_3^{(1)} & \mathcal{B}_4^{(7)} & \mathbbm{I} \\
\hline
 & \mathbbm{I} & \mathbbm{I} & -\mathbbm{I} & \prod
\end{array}
$}
\]
In particular, the observables $\mathcal{A}_1^{(2)}$ and $\mathcal{B}_2^{(1)}$ are locally unitarily equivalent to $Z \otimes \mathbbm{I} \otimes \mathbbm{I}$. Similarly, $\mathcal{A}_2^{(2)}$, $\mathcal{A}_3^{(2)}$, $\mathcal{B}_1^{(1)}$ and $\mathcal{B}_3^{(1)}$ are locally unitarily equivalent to $\mathbbm{I}\otimes X \otimes \mathbbm{I}$, $Z\otimes X\otimes \mathbbm{I}$, $\mathbbm{I}\otimes Z \otimes\mathbbm{I}$ and $Z \otimes Z \otimes \mathbbm{I}$ respectively. Hence, we obtain the following Peres--Mermin squares for Alice and Bob.
\[
\resizebox{0.8\columnwidth}{!}{$
\begin{array}{c|ccc|c}
 & y=6 & y=1 & y=7 & \\ \hline
x=2 & \mathbbm{I} \otimes X \otimes\mathbbm{I} & Z\otimes\mathbbm{I}\otimes\mathbbm{I} & Z \otimes X \otimes\mathbbm{I}  & \mathbbm{I} \\
x=4 & \mathcal{A}^{(4)}_3 & \mathcal{A}_1^{(4)} & \mathcal{A}^{(4)}_2 & \mathbbm{I} \\
x=6 & \mathcal{A}_2^{(6)} & \mathcal{A}_1^{(6)} & \mathcal{A}_3^{(6)}& \mathbbm{I}  \\ \hline

& \mathbbm{I} & \mathbbm{I} & -\mathbbm{I} & \prod
\end{array}$}
\]

\[
\resizebox{0.7\columnwidth}{!}{$
\begin{array}{c|ccc|c}
& y=6 & y=1 & y=7 &  \\
\hline
x=2 &  \mathcal{B}^{(6)}_2 & Z\otimes\mathbbm{I}\otimes\mathbbm{I} & \mathcal{B}^{(7)}_2  & \mathbbm{I}  \\
x=4 & \mathcal{B}^{(6)}_1 & \mathbbm{I}\otimes Z \otimes \mathbbm{I} & \mathcal{B}^{(7)}_1 & \mathbbm{I} \\
x=6 & \mathcal{B}_3^{(6)} & Z \otimes Z \otimes \mathbbm{I} & \mathcal{B}_4^{(7)} & \mathbbm{I} \\ \hline
& \mathbbm{I} & \mathbbm{I} & -\mathbbm{I} & \prod
\end{array}$}
\]
Our goal is to show that if $\beta_1$, $\beta_2$ and $\beta_3$ attain their maximum values i.e., $\beta_{1Q}$, $\beta_{2Q}$ and $\beta_{3Q}$ respectively and if Alice and Bob share the maximally entangled state as established in Theorem \ref{theorem1} then these conditions certify the observables on Alice's and Bob's side as stated in Theorem \ref{Theorem2}. The proof is given in the Appendix \ref{proof of lemma 2}.
\begin{widetext}
\begin{table*}[t]
\centering
\renewcommand{\arraystretch}{1}
\setlength{\tabcolsep}{5pt}
\begin{tabular}{c|c|ccc}
\hline\hline
Party & Input & \multicolumn{3}{c}{Self-tested observables} \\
\hline
\multirow{6}{*}{Alice}
& $x=1$ & $k=1$: $\mathbbm{I}\otimes Z\otimes\mathbbm{I}$ & $k=2$: $X\otimes\mathbbm{I}\otimes\mathbbm{I}$ & $k=3$: $X\otimes Z\otimes\mathbbm{I}$ \\
& $x=2$ & $k=1$: $Z\otimes\mathbbm{I}\otimes\mathbbm{I}$ & $k=2$: $\mathbbm{I}\otimes X\otimes\mathbbm{I}$ & $k=3$: $Z\otimes X\otimes\mathbbm{I}$ \\
& $x=3$ & $k=1$: $Z\otimes Z\otimes\mathbbm{I}$ & $k=2$: $X\otimes X\otimes\mathbbm{I}$ & $k=4$: $Y\otimes Y\otimes\mathbbm{I}$ \\
& $x=4$ & $k=1$: $\mathbbm{I}\otimes Z \otimes \mathbbm{I}$ & $k=2$: $Y\otimes Z\otimes A'$ & $k=3$: $Y\otimes \mathbbm{I}\otimes A'$ \\
& $x=5$ & $k=1$: $Z\otimes\mathbbm{I}\otimes\mathbbm{I}$ & $k=2$: $Z\otimes Y\otimes A'$ & $k=3$: $\mathbbm{I}\otimes Y\otimes A'$ \\
& $x=6$ & $k=1$: $Z\otimes Z\otimes \mathbbm{I}$ & $k=2$: $Y\otimes X\otimes A'$ & $k=3$: $X\otimes Y\otimes A'$ \\
\hline
\multirow{7}{*}{Bob}
& $y=1$ & $k=1$: $\mathbbm{I}\otimes Z\otimes\mathbbm{I}$ & $k=2$: $Z\otimes\mathbbm{I}\otimes\mathbbm{I}$ & $k=3$: $Z\otimes Z\otimes\mathbbm{I}$ \\
& $y=2$ & $k=1$: $X\otimes\mathbbm{I}\otimes\mathbbm{I}$ & $k=2$: $\mathbbm{I}\otimes X\otimes\mathbbm{I}$ & $k=3$: $X\otimes X\otimes\mathbbm{I}$ \\
& $y=3$ & $k=1$: $X\otimes Z\otimes\mathbbm{I}$ & $k=2$: $Z\otimes X\otimes\mathbbm{I}$ & $k=3$: $Y\otimes Y\otimes\mathbbm{I}$ \\
& $y=4$ & $k=1$: $Y\otimes\mathbbm{I}\otimes B'$ & $k=2$: $\mathbbm{I}\otimes Y\otimes B'$ & $k=3$: $Y\otimes Y\otimes\mathbbm{I}$ \\
& $y=5$ & $k=1$: $Y\otimes Z\otimes B'$ & $k=2$: $Z\otimes Y\otimes B'$ & $k=3$: $X\otimes X\otimes\mathbbm{I}$ \\
& $y=6$ & $k=1$: $Y \otimes \mathbbm{I}\otimes B'$ & $k=2$: $\mathbbm{I}\otimes X\otimes \mathbbm{I}$ & $k=3$: $Y\otimes X\otimes B'$ \\
& $y=7$ & $k=1$: $Y\otimes Z\otimes B'$ & $k=2$: $Z\otimes X\otimes \mathbbm{I}$ & $k=4$: $X\otimes Y\otimes B'$ \\
\hline\hline
\end{tabular}
\caption{Assignment of the observables to the outcomes of each four-outcome measurement. For input $x$ with projectors $\{\mathcal{A}^{(x)}_{a_1a_2}\}$, the observable associated with the outcome function $f_k(a_1,a_2)$ is $\sum_{a_1,a_2} f_k(a_1,a_2)\,\mathcal{A}^{(x)}_{a_1a_2}$ where the values of $f_k(a_1,a_2)$ are as given in Eq.~\eqref{outcome_func}, and similarly for Bob. Observables containing an odd number of $Y$'s carry the auxiliary operator $A'$ (Alice) or $B'$ (Bob), as in Theorem~\ref{Theorem2}.}
\label{tab:assignment}
\end{table*}
\end{widetext}
\begin{thm}\label{Theorem2}
If $\beta_1=\beta_2=\beta_3=9$, then, the local unitaries $U_A,U_B$ of Theorem~\ref{theorem1}, along with the observables on Alice's and Bob's side respectively appearing in $\mathcal{N}$ and $\mathcal{O}$ satisfy the algebraic relations of a Peres--Mermin square (up to  complex conjugation)  such that 
\begin{align*}
U_A\mathcal{A}^{(4)}_3U_A^\dag &= Y\otimes\mathbbm{I}\otimes A', &
U_A\mathcal{A}^{(5)}_3U_A^\dag &= \mathbbm{I}\otimes Y\otimes A', \\
U_A\mathcal{A}^{(4)}_2U_A^\dag &= Y\otimes Z\otimes A', &
U_A\mathcal{A}^{(5)}_2U_A^\dag &= Z\otimes Y\otimes A', \\
U_A\mathcal{A}^{(6)}_2U_A^\dag &= Y\otimes X\otimes A', &
U_A\mathcal{A}^{(6)}_3U_A^\dag &= X\otimes Y\otimes A'.
\end{align*}
Correspondingly, on Bob's side
\begin{align*}
U_B\mathcal{B}^{(4)}_1U_B^\dag &= Y\otimes\mathbbm{I}\otimes B', &
U_B\mathcal{B}^{(5)}_1U_B^\dag &= Y\otimes Z\otimes B', \\
U_B\mathcal{B}^{(4)}_2U_B^\dag &= \mathbbm{I}\otimes Y\otimes B', &
U_B\mathcal{B}^{(5)}_2U_B^\dag &= Z\otimes Y\otimes B', \\
U_B\mathcal{B}^{(6)}_3U_B^\dag &= Y\otimes X\otimes B', &
U_B\mathcal{B}^{(7)}_4U_B^\dag &= X\otimes Y\otimes B'
\end{align*} 
and the remaining Y- containing observables follow from the context relations. Here $A'$ and
$B'$ are dichotomic observables on the respective auxiliary systems, satisfying
$A'^2=B'^2=\mathbbm{I}$ and
$\langle\mathrm{aux}|A'\otimes B'|\mathrm{aux}\rangle=1$.
\end{thm}

Thus, we have self-tested the complete set of two-qubit Pauli observables, which forms a tomographically complete set of measurements for \(\mathbb{C}^2\otimes \mathbb{C}^2\). Table~\ref{tab:assignment} summarizes the self-tested observables for each inputs of Alice and Bob. This result will be essential when we try to certify extremal rank-one POVMs in the following section.

\subsection{Self-testing rank-one extremal POVMs}\label{sec:POVM}
Unlike projective measurements on a four-dimensional system, which admit at most four outcomes, POVMs can have more than four outcomes and may therefore allow for the generation of additional randomness. The device-independent certification of randomness requires the POVMs to be extremal, i.e., they cannot be expressed as a nontrivial convex combination of other POVMs \cite{D'Ariano_2005}.  We have
already certified the tomographically complete set of measurements on $\mathbb{C}^2\otimes \mathbb{C}^2$ and that the two parties, Alice and Bob, share two Bell pairs when they achieve the maximum quantum value of the Bell operators mentioned in the previous sections. This allows us to perform a tomographic reconstruction of extremal POVMs $n_a=\ket{n_a}\!\bra{n_a}$ of rank-one on Alice's side by measuring the correlations with the two-qubit Pauli measurements on Bob's side as described. Accordingly, we aim to certify, in a device--independent manner, the randomness generated by these POVMs. 
%\vspace{-0.1cm}
Within the device-independent framework, the dimension of the quantum system is not specified and may therefore exceed that of a two-qubit system. Nevertheless, Theorems~\ref{theorem1} and~\ref{Theorem2} show that both Alice and Bob effectively implement two-qubit Pauli measurements, up to some local unitary and complex conjugation if $\beta_{1Q}$, $\beta_{2Q}$ and $\beta_{3Q}$ attains their maximum values. Using this, we can verify that a POVM $\{N_a\}$ implemented on Alice's side generates correlations compatible with an extremal ququart POVM $\{n_a\}$, namely
\begin{equation}\label{correlation}
\left\langle N_a \otimes B_{\mu\nu} \right\rangle_{\ket{\psi'_{AB}}\otimes\ket{\mathrm{aux}}}
=\left\langle n_a \otimes \sigma_\mu \otimes \sigma_\nu \right\rangle_{\ket{\psi'_{AB}}},
\end{equation}
where 
\begin{equation}\label{two_pauli}
\begin{split}
B_{\mu\nu}=& \{
\mathbbm{I}\otimes\mathbbm{I}\otimes\mathbbm{I}, 
\mathbbm{I}\otimes {X}\otimes\mathbbm{I}, 
\mathbbm{I}\otimes{Y}\otimes B',
\mathbbm{I}\otimes{Z}\otimes\mathbbm{I},\\ &
{X}\otimes\mathbbm{I}\otimes\mathbbm{I},
{X}\otimes {X}\otimes\mathbbm{I}, 
{X}\otimes{Y}\otimes B', 
{X}\otimes{Z}\otimes\mathbbm{I}, \\& 
{Y}\otimes\mathbbm{I}\otimes B',
{Y}\otimes{X}\otimes B', 
{Y}\otimes{Y}\otimes\mathbbm{I}, 
{Y}\otimes{Z}\otimes B',\\ &
{Z}\otimes\mathbbm{I}\otimes\mathbbm{I},
{Z}\otimes{X}\otimes\mathbbm{I},
{Z}\otimes{Y}\otimes B',
{Z}\otimes{Z}\otimes\mathbbm{I}\}, 
\end{split}
\end{equation}
$\{n_a\}$ is the reference ququart POVM and $\sigma_\mu,\sigma_\nu \in \{\mathbbm{I}, X, Y, Z\}$. Also, the correlations $\left\langle n_a \otimes \sigma_\mu \otimes \sigma_\nu \right\rangle_{\ket{\psi'_{AB}}}$ contain sufficient information to determine $\{n_a\}$ on Alice's side provided that the shared state $\ket{\psi'_{AB}}$ is known in a device-dependent setting. The following theorem characterizes the form of $\{N_a\}$. The expression for $\{N_a\}$ has a similar form to that given in \cite{PhysRevResearch.2.042028}. For an explicit proof of the theorem refer to Appendix \ref{extremalpovms}.

\begin{thm}\label{POVM_self-test_thm}
If the correlations from the POVM implemented as $\{N_a\}$ are the same as those obtained from an extremal rank-one POVM $\{n_a\}$ in Eq.~\eqref{correlation}, then the POVM $\{N_a\}$ must be of the form,
\begin{equation}\label{POVM_reducing criteria}
\begin{split}
N_a=&\ket{n_a}\!\bra{n_a}\otimes A'_+ +\ket{n_a^*}\!\bra{n_a^*}\otimes A'_-\\&+\ket{n_a}\!\bra{n_a^*}\otimes K_a'+\ket{n_a^*}\!\bra{n_a}\otimes K_a'^\dagger
\end{split}    
\end{equation}
where $\ket{n_a^*}$ is the complex conjugate of $\ket{n_a}$, and $A_{\pm}'$ are projectors onto the $\pm1$ eigenspaces of the auxiliary operator $A'$ of Theorem~\ref{Theorem2}, and $K_a'=\sum p_j|j_+\rangle\langle j_-|$, $p_j \le 1$ such that
\begin{equation}\label{KKdagger}
    K'_a K'^{\dag}_a \leq A'_{+} \qquad K'^\dag_a K'_a \leq A'_{-}.
\end{equation} where $|j_{\pm}\rangle$ are eigenvectors of $A_\pm'$.
\end{thm}
The space of complex symmetric \(d\times d\) matrices has dimension
\(\frac{d(d+1)}{2}\). Thus, for \(d=4\), at most \(10\) such matrices can
be linearly independent. 
Further, we can check that for any two qubit state $\ket{n_a}$, the quantity $\operatorname{Tr}\{|n_a\rangle\!\langle n_a^*|(\sigma_\mu\otimes Y)\}=0$ and $\operatorname{Tr}\{|n_a\rangle\!\langle n_a^*|(Y\otimes \sigma_\mu)\}=0$ for  $\sigma_\mu\in\{\mathbbm{I},X,Z\}$. Hence the matrices $|n_a\rangle\!\langle n_a^*|$ are constrained to the 10-dimensional space spanned by $\{
\mathbbm{I}\otimes\mathbbm{I}\otimes\mathbbm{I}, 
\mathbbm{I}\otimes {X}\otimes\mathbbm{I},
\mathbbm{I}\otimes{Z}\otimes\mathbbm{I},
{X}\otimes\mathbbm{I}\otimes\mathbbm{I},
{X}\otimes {X}\otimes\mathbbm{I},  
{X}\otimes{Z}\otimes\mathbbm{I},
{Y}\otimes{Y}\otimes\mathbbm{I},
{Z}\otimes\mathbbm{I}\otimes\mathbbm{I},
{Z}\otimes{X}\otimes\mathbbm{I},
{Z}\otimes{Z}\otimes\mathbbm{I}\}$.
The reconstruction is therefore complete precisely when the matrices
$\ket{n_a}\!\bra{n_a^*}$ are linearly independent, in which case
Eq.~\eqref{POVM_reducing criteria} forces $K'_a=0$ for every $a$ and
\begin{equation}
N_a=\ket{n_a}\!\bra{n_a}\otimes A'_++\ket{n_a^*}\!\bra{n_a^*}\otimes A'_- .
\end{equation}
Since the space of complex symmetric matrices has dimension $10$ for $d=4$, this
is possible only for at most $10$; for outcomes greater than $10$, nonzero $K'_a$ always
exist and the POVM is only partially determined. The lemma in Appendix~\ref{linear independence}  gives a sufficient condition for the operators $\ket{n_a}\!\bra{n_a^*}$ to be linearly independent.  The appendix also gives an example where a $10$-outcome POVM $\ket{n_a}\!\bra{n_a}$ is extremal, while the matrices $\ket{n_a}\!\bra{n_a^*}$ are not linearly independent.
%\vspace{-0.6cm}
\subsection{DI randomness generation} \label{sec:randomness}
The self-testing of extremal POVMs will be crucial for the generation of randomness Device-independently. 
The self-testing statement also constrains the correlations that can
arise in the presence of an adversary Eve. Let $E$ denote a system held
by Eve and let $\rho_{ABE}$ be an extension of the state shared by
Alice and Bob. Up to the local unitaries identified by the
self-test, the global state takes the form
\begin{equation}
\rho_{ABE}=
\ket{\psi'}\bra{\psi'}_{AB}
\otimes
\sigma_{A'B'E},
\end{equation}
with $\sigma_{A'B'}=\operatorname{Tr}_E\!\left[\sigma_{A'B'E}\right]$. This follows because Theorem \ref{theorem1} certifies $\ket{\psi_{AB}} = \ket{\psi'_{AB}}\otimes\ket{\mathrm{aux}}$ with $\ket{\psi'_{AB}}$ pure, so Eve's purification can only touch the auxiliary factor. Eve's measurement on $E$ can be viewed as preparing an ensemble of
auxiliary states for Alice and Bob. In particular, for a POVM
$\{\Pi_e\}$, the state conditioned on outcome $e$ is
\begin{equation}
\sigma_{A'B'|e}
=
\frac{
\operatorname{Tr}_{E}
\!\left[
(\mathbbm{I}_{A'B'}\otimes\Pi_e)
\sigma_{A'B'E}
\right]
}{p_e},
\end{equation}
where $p_e=
\operatorname{Tr}
\!\left[
(\mathbbm{I}_{A'B'}\otimes\Pi_e)
\sigma_{A'B'E}
\right].$
These conditional states form a convex decomposition of the
auxiliary state,
\begin{equation}
\sigma_{A'B'}
=
\sum_e p_e\,\sigma_{A'B'|e}.
\end{equation}
Hence, the correlations observed by Alice using her POVM $\{N_a\}$ and Bob using $\{M_b\}$ can equivalently
be regarded as an average over the correlations from 
states conditioned by Eve's outcomes
\begin{equation}
\langle N_a\otimes M_b\rangle
=
\sum_e p_e\langle N_a\otimes M_b\rangle_e,
\end{equation}
We discuss in Appendix \ref{randomness} that the conditional joint statistics $\langle N_a\otimes M_b\rangle_e$ observed by Alice and Bob for outcomes $a$ and $b$ are exactly the same as those obtained by measuring the corresponding reference extremal POVMs $\{n_a\}$ and $\{m_b\}$ on the reference state $\lvert\psi'_{AB}\rangle$ if Alice employs a $16$-outcome POVM $\{N_a\}$ and Bob employs a POVM $\{M_b\}$ with at most $10$ outcomes where $\ket{m_b}\!\bra{m_b^*}$ are linearly independent. Consequently, Eve can do no better than guessing the most likely reference outcome. The same argument applies to the more general case in which Alice and Bob use POVMs with at most $16$ and $10$ outcomes, respectively.
\subsubsection{Global Randomness}
Let Alice measure with a POVM $\{n_a\}_{a=1}^{N_A'}$ and Bob measure with a POVM $\{m_b\}_{b=1}^{M_B'}$ on $\mathbb{C}^4$, where $N_A'$ and $M_B'$ are the number of outcomes on both sides. Since $\{n_a\}$ and $\{m_b\}$ each form a POVM, $n_a, m_b \ge 0$ and $\sum_a n_a = \sum_b m_b = \mathbbm{I}$. They share $\ket{\psi'_{AB}}$ and obtain the statistics as $p(a,b) = \bra{\psi'_{AB}}\, n_a \otimes m_b \,\ket{\psi'_{AB}}.$ The statistics are uniform if $p(a,b) = \frac{1}{N_A' M_B'} \text{ }$ for all $a$ and $b$. The following theorem gives a necessary condition for when a uniform statistics can be obtained, given that they measure two Bell pairs. For a detailed proof of the theorem, see appendix~\ref{nece_cond:global_randomness}
\begin{thm} \label{theorem_4}
Let us consider the two POVMs, each with linearly independent effects $\{n_a\}_{a=1}^{N_A'}$ and $\{m_b\}_{b=1}^{M_B'}$. If measuring $\ket{\psi'}$ with these POVMs yields exactly uniform statistics, then
\begin{equation}
N_A' + M_B' \le 17.
\end{equation}
\end{thm}
The Appendix~\ref{Global randomness} given as example certifying $\log_252\approx5.70$ bits of global randomness in a scenario where Alice employs a $4$-outcome POVM and Bob employs a $13$-outcome POVM.
\subsubsection{Local Randomness}
Alice can trivially extract 4 bits of local randomness by using the extremal rank-one SIC POVM. The explicit construction of the SIC POVM is discussed in Appendix~\ref{local randomness}.
\subsection{Quantum key distribution}\label{sec:QKD}
Quantum key distribution is the distribution of a secret key between two distant parties, Alice (A) and Bob (B), in the presence of an eavesdropper, Eve (E). Unlike classical public-key cryptography, whose security relies on the assumed computational hardness of certain problems, the security of QKD is based on the laws of quantum mechanics and holds against an adversary with unlimited computational power, provided the classical communication is authenticated. In a device-independent (DI) scenario, Alice and Bob do not trust their devices. Instead, security is certified from the observed statistics alone, typically through the violation of a Bell inequality. The key rate $r$ is the number of secret bits that can be extracted per round of the protocol in the asymptotic limit, where “secret” means that the key is correct, uniformly random, and independent of Eve’s information. 

Let a and b denote the outcomes of Alice and Bob, and A and B the corresponding random variables their measurement outcomes. In the context of DI-QKD, the Devetak--Winter rate \cite{10.1098/rspa.2004.1372,Ac_n_2007}, applied to collective attacks,
provides a lower bound on the key rate that can be certified from the correlations $p(a,b|x,y)$ where $(x,y)$ are the corresponding settings. The bound is given as
\begin{equation}\label{key rate}
    r\geq  H(A|E)-H(A|B)
\end{equation}
where, $H(A|B)$ is the conditional Shannon entropy of the observed distribution. It quantifies the information leaked during error correction, while H(A|E) quantifies Eve's uncertainty about Alice's outcomes, which determines bits of key that privacy amplification can extract. Many states and measurements reproduce the same statistics $p(a,b|x,y)$, so $ H(A|E)=\inf H(A|E)_\rho $ where the infimum is taken over all states $\rho_{{ABE}}$ and measurements
$\{\mathcal{A}^x_a\},\{\mathcal{B}^y_b\}$ with $p(a,b|x,y)=\text{Tr}\big[\rho_{{ABE}}\,(\mathcal{A}^x_a\otimes \mathcal{B}^y_b\otimes\mathbbm{I}_E)\big]$. The worst case is what makes the bound device-independent. Alice's outcome $a=(a_1,a_2)$ is
recorded in a classical register, together with Eve's conditional state:
\begin{equation}
\rho_{AE}=\sum_{a=(a_1,a_2)}|a\rangle\!\langle a|\otimes
\text{Tr}_{{AB}}\!\big[(A_a\otimes\mathbbm{I}_B\otimes\mathbbm{I}_E)\,
\rho_{{ABE}}\big],
\end{equation}
and $H(A|E)_\rho=S(\rho_{{AE}})-S(\rho_{E})$ with
$S(\rho)=-\text{Tr}\rho\log_2\rho$. Moreover, the expression $H(A|E)-H(A|B)$ refers to the number of bits of information Alice shares with Bob that she does not share with Eve.

\begin{thm}\label{Theorem 5}
If Bell operator \eqref{bell operator} achieves the maximal quantum value of 9, a key rate $r=2$ bits per key-generation round can be certified from the Bell scenario considered above.
\end{thm}
\begin{proof}
Without loss of generality let Bob have the additional, uncharacterized input labeled as $y=0$ and Alice use input $x=3$ for key
generation.

% spaces left for consistency in the typo correction document
% as the correction document had corrections linked to lines for easy access

By Theorem~\ref{theorem1}, applied to a purification of the state that includes
Eve, the state is $\ket{\psi'_{AB}}\otimes\ket{\mathrm{aux}}$ up to local unitaries, where
the auxiliary state may be entangled with Eve's system, and Alice's measurement $x=3$ acts
as the joint measurement of $Z\otimes Z\otimes\mathbbm{I}$ and
$X\otimes X\otimes\mathbbm{I}$, i.e., trivially on the auxiliary system. \\ Since
$\ket{\psi'_{AB}}$ is pure, Eve can only be correlated with the auxiliary system.
Moreover, Alice's reduced state on her two qubits is $\mathbbm{I}/4$ and the joint
eigenprojectors of $Z\otimes Z$ and $X\otimes X$ have rank one, so $(a_1,a_2)$ is
uniformly distributed and independent of $E$, and $H(A|E)=H(A)=2$. The term $H(A|B)$ is
obtained directly from the observed data. In the ideal case,
$\langle (Z\otimes Z)_A\otimes(Z\otimes Z)_B\rangle_{\psi'}
=\langle (X\otimes X)_A\otimes(X\otimes X)_B\rangle_{\psi'}=1$, so Bob's outcomes coincide
with Alice's and $H(A|B)=0$. Bob's key measurement need not be certified, because
$H(A|E)$ depends only on the state and on Alice's self-tested measurement.
\end{proof}
\subsection{Device-independent certification of all entangled states of local dimension four}\label{sec:DIEW-main}
In this subsection, we show that the self-testing of the two Bell pairs and of all two-qubit Pauli observables (Theorems~\ref{theorem1} and \ref{Theorem2}) can be used to certify, in a device-independent way, the entanglement of \emph{every} entangled state $\rho_{AB}$ acting on $\mathbb{C}^4\otimes\mathbb{C}^4$, including entangled states that admit a local hidden-variable model in the standard Bell scenario. Our construction follows the network approach of Bowles \emph{et al.}~\cite{Bowles2018PRL,Bowles2018PRA}, in which measurement-device-independent entanglement witnesses~\cite{Buscemi2012,Branciard2013} are promoted to the fully device-independent regime by self-testing the quantum inputs. The main difference is that the inputs are now prepared by the Peres--Mermin-square self-tests of the previous sections, which (i) involve only fully nonlocal correlations, (ii) require fewer measurement settings, and (iii) fix the complex-conjugation ambiguity of all $Y$-containing observables to a \emph{single} global flag, so that no additional Bell-state measurements are needed to align the reference frames of the two qubits.
\subsubsection{The network scenario}
We consider four parties, Charlie, Alice, Bob and Daisy, arranged in a line network (see Fig.~\ref{fig:network}). Three independent sources distribute the states $\rho_{CA_0}\in\mathcal{L}(\mathcal{H}_C\otimes\mathcal{H}_{A_0})$, $\rho_{AB}\in\mathcal{L}(\mathcal{H}_A\otimes\mathcal{H}_B)$ and $\rho_{B_0D}\in\mathcal{L}(\mathcal{H}_{B_0}\otimes\mathcal{H}_D)$. The aim is to certify the entanglement of $\rho_{AB}$; the auxiliary states $\rho_{CA_0}$ and $\rho_{B_0D}$ may (and will) be entangled. Charlie and Daisy have six inputs each, $z,w\in\{1,\dots,6\}$, with four outcomes $c=(c_1,c_2)$ and $d=(d_1,d_2)$, $c_i,d_i\in\{\pm1\}$. Alice and Bob act jointly on their two subsystems; they have seven inputs $x,y\in\{1,\dots,7\}$ with four outcomes each, plus one additional binary input $x=\star$, $y=\star$ with outcomes $a,b\in\{+,-\}$. The observed correlations are
\begin{multline}\label{eq:netcorr}
p(c,a,b,d|z,x,y,w)=\\
\tr\Big[\big(C_{c|z}\otimes M^{A_0A}_{a|x}\otimes N^{BB_0}_{b|y}\otimes D_{d|w}\big)\,\big(\rho_{CA_0}\otimes\rho_{AB}\otimes\rho_{B_0D}\big)\Big],
\end{multline}
where all measurement operators are unknown. As usual we purify the auxiliary states and take all measurements to be projective without loss of generality. We make the following assumptions: (a) the states and measurements are described by quantum theory; (b) the rounds are independent and identically distributed; and (c) the network of Fig.~\ref{fig:network} correctly describes the experiment, i.e., the three sources are independent and each state interacts only with the two parties it is sent to.
\subsubsection{Self-testing step}
In the rounds $x,y\in\{1,\dots,7\}$ and $z,w\in\{1,\cdots,6\}$, Charlie and Alice (on $A_0$) play the three Peres--Mermin games of Sec.~\ref{sec:PM} and Sec.\ref{sec:Pauli}, with Charlie in the role of the party having six inputs (whose contexts are the rows of the squares) and Alice in the role of the party having seven inputs (whose contexts are the columns). Bob (on $B_0$) and Daisy play the same games, with Daisy in the role of Charlie. For each input $z$, Charlie's four projectors $C_{c_1c_2|z}$ define the two observables
\be\label{eq:Cobs}
C^{(z)}_i=\sum_{c_1,c_2}c_i\,C_{c_1c_2|z},\qquad i=1,2,
\ee
and their ideal (reference) form is given by the two-qubit Pauli observables listed in Table~\ref{tab:charlie}. The third observable of each context is fixed by the product relations of the square [with the sign $-1$ for $z=3$, as in Eq.~\eqref{outcome_func} (k=4)].

\begin{table}[t]
\centering
\renewcommand{\arraystretch}{1.25}
\begin{tabular}{c|c|c|c}
\hline\hline
$z$ & $\sigma^{(z)}_1$ & $\sigma^{(z)}_2$ & third observable \\
\hline
1 & $\mathbbm{I}\otimes Z$ & $X\otimes \mathbbm{I}$ & $X\otimes Z$ \\
2 & $Z\otimes \mathbbm{I}$ & $\mathbbm{I}\otimes X$ & $Z\otimes X$ \\
3 & $Z\otimes Z$ & $X\otimes X$ & $Y\otimes Y$ \\
4 & $\mathbbm{I}\otimes Z$ & $Y\otimes Z$ & $Y\otimes \mathbbm{I}$ \\
5 & $Z\otimes \mathbbm{I}$ & $Z\otimes Y$ & $\mathbbm{I}\otimes Y$ \\
6 & $Z\otimes Z$ & $Y\otimes X$ & $X\otimes Y$ \\
\hline\hline
\end{tabular}
\caption{Reference observables of Charlie (and Daisy). Input $z$ corresponds to the row $x=z$ of the Peres--Mermin squares of Theorems~\ref{theorem1} and \ref{Theorem2}. Together, the six contexts contain all fifteen nontrivial two-qubit Pauli observables.}
\label{tab:charlie}
\end{table}

Let us define the reference projectors
\be\label{eq:refproj}
\Pi_{c|z}=\frac{1}{4}\big(\I+c_1\sigma^{(z)}_1\big)\big(\I+c_2\sigma^{(z)}_2\big),\ \ c=(c_1,c_2)\in\{\pm1\}^2,
\ee
acting on $\mathbb{C}^2\otimes\mathbb{C}^2\cong\mathbb{C}^4$. The self-testing results of the previous sections can then be rephrased as a certification of Charlie's complete four-outcome measurements.
\subsubsection{Entanglement certification}
Let $W$ be an entanglement witness for the state $\rho_{AB}$ of interest, i.e., $\tr(W\sigma_{AB})\geq0$ for all separable $\sigma_{AB}$ and $\tr(W\rho_{AB})<0$, and decompose it as in Eq.~\eqref{eq:Wdecomp}. We consider the quantity
\be\label{eq:Ineq}
\mathcal{I}=\sum_{c,d}\sum_{z,w=1}^{6}\omega^{zw}_{cd}\;p(c,+,+,d|z,\star,\star,w),
\ee
where $\omega^{zw}_{cd}\in\mathbb{R}.$
The protocol reads as follows.
\begin{enumerate}[label=(\roman*)]
\item \emph{Generation of correlations.} The parties perform local measurements and estimate $p(c,a,b,d|z,x,y,w)$.
\item \emph{Self-testing.} Verify that the marginals $p(c,a|z,x)$ and $p(b,d|y,w)$, $x,y\in\{1,\dots,7\}$, achieve $\beta_1=\beta_2=\beta_3=9$.
\item \emph{Entanglement certification.} Verify that $\mathcal{I}<0$.
\end{enumerate}

\begin{thm}\label{thm:DIEW}
If step (ii) is satisfied, then $\mathcal{I}\geq0$ for every separable state $\rho_{AB}$. Conversely, for every entangled state $\rho_{AB}$ on $\mathbb{C}^4\otimes\mathbb{C}^4$ there exists a quantum strategy satisfying step (ii) such that $\mathcal{I}<0$. Hence, the entanglement of every bipartite entangled state of local dimension (at most) four can be certified device-independently in the network of Fig.~\ref{fig:network}.
\end{thm}
The proof is given in Appendix~\ref{sec:app:DIEW}.
\begin{figure}[t]
\centering
\begin{tikzpicture}[
  box/.style={draw,thick,rounded corners=2pt,minimum width=0.85cm,minimum height=0.65cm,font=\small},
  src/.style={densely dotted,thick}]
\node[box] (C) at (0,0) {$C$};
\node[box] (A) at (2.3,0) {$A$};
\node[box] (B) at (4.6,0) {$B$};
\node[box] (D) at (6.9,0) {$D$};
\draw[src] (C) -- node[above,font=\scriptsize]{$\rho_{CA_0}$} (A);
\draw[src] (A) -- node[above,font=\scriptsize]{$\rho_{AB}$} (B);
\draw[src] (B) -- node[above,font=\scriptsize]{$\rho_{B_0D}$} (D);
\foreach \n/\i/\o in {C/z/c,A/x/a,B/y/b,D/w/d}{
\draw[->] ($(\n.north)+(0,0.45)$) node[above,font=\scriptsize]{$\i$} -- (\n.north);
\draw[->] (\n.south) -- ($(\n.south)+(0,-0.45)$) node[below,font=\scriptsize]{$\o$};}
\end{tikzpicture}
\caption{Line network for device-independent entanglement certification. The marginal correlations $p(c,a|z,x)$ and $p(b,d|y,w)$, $x,y\in\{1,\dots,7\}$, self-test the auxiliary states and the measurements of Charlie and Daisy via the Peres--Mermin squares. In the rounds $x=y=\star$, Alice and Bob perform a joint binary measurement on their two subsystems, and the correlations $p(c,+,+,d|z,\star,\star,w)$ certify the entanglement of $\rho_{AB}$.}
\label{fig:network}
\end{figure}
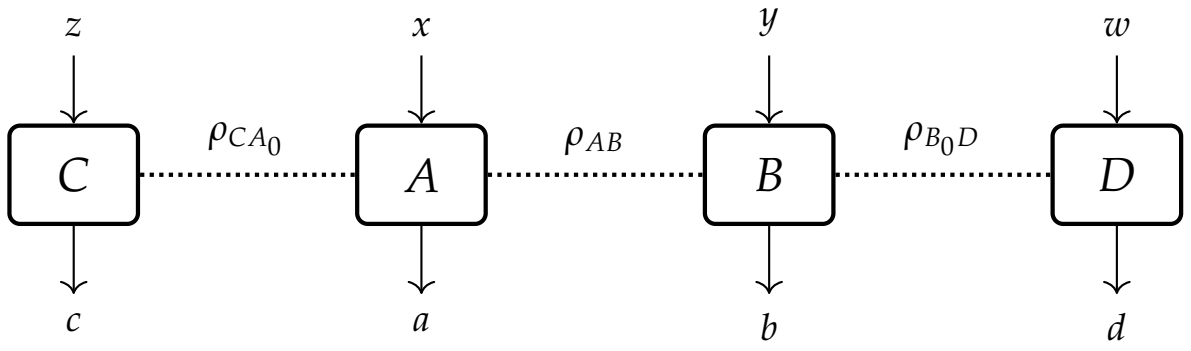

\section{Conclusion}\label{sec:conclusion}
In this paper, we have shown that the perfect correlations of the Peres--Mermin square self-test all fifteen nontrivial two-qubit Pauli observables. Attaining $\beta_1=9$ certifies two maximally entangled qubit pairs together with the real Pauli observables, and combining three squares that share one context on each side certifies the remaining observables, with the complex-conjugation ambiguity reduced to a single global flag. The protocol needs only six and seven four-outcome measurements, relies solely on perfect correlations, and requires no alignment measurement. This tomographically complete set allows extremal rank-one POVMs on $\mathbb{C}^4$ to be self-tested up to complex conjugation (completely for at most ten outcomes when the operators $\ket{n_a}\!\bra{n_a^*}$ are linearly independent). It also certifies $4$ bits of local and $\log_2 52\approx5.70$ bits of global randomness, $2$ bits of device-independent key per key-generation round, and the entanglement of every entangled state of local dimension four in a network with few measurement settings.

Several questions remain open. First, our results assume ideal correlations; robust versions of Theorem~\ref{theorem1} and Theorem~\ref{Theorem2}, and their noise-tolerant bounds on randomness, key rate and entanglement certification, remain to be established. Second, a natural extension is to self-test all $4^n-1$ nontrivial $n$-qubit Pauli observables from perfect correlations. Key questions are how the number of settings scales with $n$ and whether the conjugation ambiguity can still be reduced to a single global flag. Local dimensions that are not powers of two would need different tools, since Peres--Mermin-type parity arguments built from generalized Pauli observables are unavailable in odd prime dimensions. Third, it remains open whether POVMs with more than ten outcomes can be fully self-tested. Answering this would establish sharper bounds, such as determining whether the bound $N_A'+M_B'\le17$ in Theorem~\ref{theorem_4}  for uniform statistics can be saturated by more balanced
outcome numbers, such as $8$ and $9$, which could give $\log_2 72\approx6.17$ bits of global randomness. High min-entropy may also be achievable via partial self-testing, using strategies where uniform statistics emerge as a limit of near-uniform ones; an approach used for a single qubit in \cite{PhysRevResearch.2.042028}. Notably, for the two-qubit subsystem case, we have computationally identified a strategy exhibiting near-uniform statistics, using a 16-outcome POVM on one subsystem and a 10-outcome POVM on the other.

%%%%%%%%%%%%%%%%%%%%%%%%%%%%%%%%%%%%%
%\subsection*{AI statement} All analytical calculations and research results presented in this work were obtained without the assistance of AI tools. AI tools such as ChatGPT (free tier, OpenAI; GPT-4o / GPT-5 series, accessed 2025-2026) were used only for language editing during the final preparation of the manuscript.

\subsubsection*{Acknowledgment} AS and DS acknowledge support from STARS (STARS/STARS-2/2023-0809), Govt. of India.

\bibliography{ref}

\appendix
\makeatletter

\renewcommand\section{\@startsection{section}{1}{0pt}
  {1.5ex plus 1ex minus .2ex}
  {1ex plus .2ex}
  {\centering\normalfont\bfseries}}
\makeatother

\renewcommand{\thesection}{\Alph{section}}
\renewcommand\appendixname{Appendix}
\onecolumngrid
\renewcommand\appendixname{Appendix}
\renewcommand{\thesection}{\Alph{section}}
\section {Proof of ideal self-testing of the PM square}\label{AppendixA}
\subsection{Self-testing of observables}
Without loss of generality, we can take the shared state $\ket{\psi_{AB}}$ between Alice and Bob to be pure and the measurements acting on the supports of the reduced density operators of Alice and Bob, $\rho_A$ and $\rho_B$, to be  projective. As discussed previously, the measurements on each side of Alice and Bob produce four possible outcomes corresponding to the output bits $a_i$ and $b_i$ where $i\in\{1,2\}$ and hence measurement operators can be represented as a set of four projectors i.e., $\big\{\mathcal{A}^{(x)}_{{a_1,a_2}}\big\}$ and $\big\{\mathcal{B}^{(y)}_{{b_1,b_2}}\big\}$
$\forall x,y\in\{1,2,3\}$, where $\mathcal{A}^{(x)}_{{a_1,a_2}}$  and $\mathcal{B}^{(y)}_{{b_1,b_2}}$ are projectors satisfying the properties that $\mathcal{A}^{(x)}_{{a_1,a_2}}\mathcal{A}^{(x)}_{{a'_1,a'_2}}=\delta_{a_1,a'_1}\delta_{a_2,a'_2}\mathcal{A}^{(x)}_{a_1,a_2}$ and $\sum_{a_1,a_2}\mathcal{A}^{(x)}_{{a_1,a_2}}=\mathbbm{I}$, where $\mathbbm{I}$ is the identity operator, and similarly for $\mathcal{B}^{(y)}_{{b_1,b_2}}$.  Moreover, the three mutually commuting operators associated with a given
input in a row of the square for Alice and a column for Bob can be expressed as linear combinations of four projectors, constructed so as 
to fulfill some of the defining constraints of a Peres--Mermin square.

The observables $\mathcal{A}^{(x)}_k$ for $k\in\{1,2,3,4\}$  corresponding to the outcome functions $f_k(a_1,a_2)$ appearing in Eq.~\ref{bell operator} are defined as $\sum_{a_1,a_2} f_k(a_1,a_2)\,\mathcal{A}^{(x)}_{a_1a_2}$ where the outcome functions for each $k$ are mentioned in the main text in Sec.~\ref{sec:PM}. Explicitly,
\begin{equation}\label{equation for A}
\begin{split}  
\mathcal{A}_1^{(x)}=\sum_{a_1,a_2}&a_1 \mathcal{A}^{(x)}_{{a_1,a_2}}\qquad\mathcal{A}_2^{(x)}=\sum_{a_1,a_2}a_2 \mathcal{A}^{(x)}_{{a_1,a_2}}\\&\mathcal{A}_3^{(x)}=\sum_{a_1,a_2}a_1a_2 \mathcal{A}^{(x)}_{{a_1,a_2}}
\end{split}
\end{equation}
for $x\in\{1,2\}$ and for $x=3$,
\begin{equation} \label{equation for A1}
\begin{split}
\mathcal{A}_1^{(3)}=\sum_{a_1,a_2}&a_1 \mathcal{A}^{(3)}_{{a_1,a_2}}\qquad\mathcal{A}_2^{(3)}=\sum_{a_1,a_2}a_2 \mathcal{A}^{(3)}_{{a_1,a_2}}\\&\mathcal{A}_4^{(3)}=\sum_{a_1,a_2}-a_1a_2 \mathcal{A}^{(3)}_{{a_1,a_2}}.
\end{split}    
\end{equation}
Similarly, towards Bob's end
\begin{equation}\label{equation for B}
\begin{split} 
\mathcal{B}_1^{(y)}=\sum_{b_1,b_2}&b_1 \mathcal{B}^{(y)}_{{b_1,b_2}}\qquad \mathcal{B}_2^{(y)}=\sum_{b_1,b_2}b_2 \mathcal{B}^{(y)}_{{b_1,b_2}}\\&\mathcal{B}_3^{(y)}=\sum_{b_1,b_2}b_1b_2 \mathcal{B}^{(y)}_{{b_1,b_2}}
\end{split}
\end{equation}
for $y\in\{1,2,3\}$ and the relations above show that these operators fulfill some of the defining product relations of a Peres--Mermin square i.e., $\prod_{k=1,2,3}\mathcal{A}_k^{(x)}=\mathbbm{I}_A$ for $x\in\{1,2\}$ and $\mathcal{A}_1^{(3)}\mathcal{A}_2^{(3)}\mathcal{A}_4^{(3)}=-\mathbbm{I}$ on Alice's end and $\prod_{k=1,2,3}\mathcal{B}_k^{(y)}=\mathbbm{I}_B$ for $y\in\{1,2,3\}$ on Bob's end by construction. Now, we aim to show that the constructed operators as mentioned in equations \eqref{equation for A}, \eqref{equation for A1} and \eqref{equation for B} satisfy the other six relations of the PM square,
i.e. $\prod_{x=1,2,3}\mathcal{A}_k^{(x)}=\mathbbm{I}_A$ for $k\in\{1,2\}$ and $\mathcal{A}_3^{(1)}.\mathcal{A}_3^{(2)}.\mathcal{A}_4^{(3)}=\mathbbm{I}$ towards Alice's end and $\prod_y\mathcal{B}_k^{(y)}=\mathbbm{I}_B$ for  $k\in\{1,2\}$ and $\prod_y\mathcal{B}_3^{(y)}=-\mathbbm{I}_B$ towards Bob's end. For brevity, we denote $\ket{\psi_{AB}}$ as $\ket{\psi}$

We define 
\begin{equation}
\rho^{(x)}_{a_1,a_2}=\mathrm{Tr}_{A}\big[\big(\mathcal{A}^{(x)}_{{a_1,a_2}}\otimes \mathbbm{I}\big)\ket{\psi}\!\bra{\psi}\big]
\end{equation}
which corresponds to the unnormalised post-measurement state on Bob’s subsystem conditioned on Alice’s outcome. Using the fact that $\sum_{a_1,a_2}\mathcal{A}^{(x)}_{{a_1,a_2}}=\mathbbm{I}$, it follows that 
\begin{equation}\label{reduced state equation}
\sum_{a_1,a_2} \rho^{(x)}_{a_1,a_2}=\rho_{B},
\end{equation}
where $\rho_{B}$ denotes the reduced state on Bob's side. Analogously, we define $\rho^{(x)}_{k}$ for outcome functions $f_k(a_1,a_2)$ in a similar fashion. We can write it explicitly for each $x\in\{1,2\}$ as 
\begin{equation}\label{equation of rho}
\begin{split}
\rho_1^{(x)}=\sum_{a_1,a_2}&a_1 \rho^{(x)}_{{a_1,a_2}}\qquad \rho_2^{(x)}=\sum_{a_1,a_2}a_2 \rho^{(x)}_{{a_1,a_2}}\\&\rho_3^{(x)}=\sum_{a_1,a_2}a_1a_2 \rho^{(x)}_{{a_1,a_2}},
\end{split}
\end{equation} 
and
\begin{equation}
\begin{split}
\rho_1^{(3)}=\sum_{a_1,a_2}&a_1 \rho^{(3)}_{{a_1,a_2}}\qquad \rho_2^{(3)}=\sum_{a_1,a_2}a_2 \rho^{(3)}_{{a_1,a_2}}\\&\rho_4^{(3)}=\sum_{a_1,a_2}-a_1a_2 \rho^{(3)}_{{a_1,a_2}}.
\end{split}
\end{equation}
Similarly, we define $\mathbbm{I}^{(x)}_{a_1,a_2}$ as the projector onto the support of $\rho^{(x)}_{a_1,a_2}$. Since the Bell operator consists of nine terms, each bounded in magnitude by 1, the algebraic maximum of the Bell expression is 9, which is achieved only if every term contributes maximally \cite{PhysRevA.85.032107}. In particular, $\mathrm{Tr}\big(\mathcal{B}^{(1)}_1\rho^{(1)}_1\big)=1$. Using equations \eqref{equation for B} and \eqref{equation of rho}, we obtain,
\begin{equation}
\mathrm{Tr}\big[\big(\mathcal{B}^{(1)}_{+1,+1}+\mathcal{B}^{(1)}_{+1,-1}-\mathcal{B}^{(1)}_{-1,+1}-\mathcal{B}^{(1)}_{-1,-1}\big)\big(\rho^{(1)}_{+1,+1}+\rho^{(1)}_{+1,-1}-\rho^{(1)}_{-1,+1}-\rho^{(1)}_{-1,-1}\big)\big]=1
\end{equation}
which simplifies to
\begin{equation}\label{summation of terms}
\lambda_1+\lambda_2-\lambda_3-\lambda_4=1
\end{equation}
where
\begin{equation}
\begin{split}
&\lambda_1=\mathrm{Tr}\big[\big(\mathcal{B}^{(1)}_{+1,+1}+\mathcal{B}^{(1)}_{+1,-1}\big)\big(\rho^{(1)}_{+1,+1}+\rho^{(1)}_{+1,-1}\big)\big] \qquad \lambda_2=\mathrm{Tr}\big[\big(\mathcal{B}^{(1)}_{-1,+1}+\mathcal{B}^{(1)}_{-1,-1}\big)\big(\rho^{(1)}_{-1,+1}+\rho^{(1)}_{-1,-1}\big)\big]\\
&\lambda_3=\mathrm{Tr}\big[\big(\mathcal{B}^{(1)}_{+1,+1}+\mathcal{B}^{(1)}_{+1,-1}\big)\big(\rho^{(1)}_{-1,+1}+\rho^{(1)}_{-1,-1}\big)\big]\qquad \lambda_4=\mathrm{Tr}\big[\big(\mathcal{B}^{(1)}_{-1,+1}+\mathcal{B}^{(1)}_{-1,-1}\big)\big(\rho^{(1)}_{+1,+1}+\rho^{(1)}_{+1,-1}\big)\big].
\end{split}
\end{equation}
Since each $\lambda_i$ is a trace of a product of two positive semi-definite operators, each of the terms $\lambda_i$ is non-negative. Moreover, $\sum_i\lambda_i=1$ due to the fact that $\sum_{b_1,b_2}\mathcal{B}^{(y)}_{b_1,b_2}=\mathbbm{I}_B.$ Therefore, Eq. \eqref{summation of terms} holds only if $\lambda_1+\lambda_2=1$ and $\lambda_3=\lambda_4=0$, which implies
\begin{equation}\label{eq12}
\begin{gathered}
\big(\mathcal{B}^{(1)}_{+1,+1}+\mathcal{B}^{(1)}_{+1,-1}\big)\big|_{\mathrm{supp}(\rho^{(1)}_{-1,+1})\cup\mathrm{supp}(\rho^{(1)}_{-1,-1})}=0,
\qquad
\big(\mathcal{B}^{(1)}_{+1,+1}+\mathcal{B}^{(1)}_{+1,-1}\big)\big|_{\mathrm{supp}(\rho^{(1)}_{+1,+1})\cup\mathrm{supp}(\rho^{(1)}_{+1,-1})}=\mathbbm{I},\\
\big(\mathcal{B}^{(1)}_{-1,+1}+\mathcal{B}^{(1)}_{-1,-1}\big)\big|_{\mathrm{supp}(\rho^{(1)}_{-1,+1})\cup\mathrm{supp}(\rho^{(1)}_{-1,-1})}=\mathbbm{I}.
\end{gathered}
\end{equation}
However, the second and third equations of Eq.\eqref{eq12} need more justification. They state that
\begin{equation}
\begin{split}
\mathrm{Tr}\big[\big(\mathcal{B}^{(1)}_{+1,+1}+\mathcal{B}^{(1)}_{+1,-1}\big)\big(\rho^{(1)}_{+1,+1}+\rho^{(1)}_{+1,-1}\big)\big]=\mathrm{Tr}\big[\rho^{(1)}_{+1,+1}+\rho^{(1)}_{+1,-1}\big]&
,\text{and similarly} 
\\\mathrm{Tr}\big[\big(\mathcal{B}^{(1)}_{-1,+1}+\mathcal{B}^{(1)}_{-1,-1}\big)\big(\rho^{(1)}_{-1,+1}+\rho^{(1)}_{-1,-1}\big)\big]=\mathrm{Tr}\big[\rho^{(1)}_{-1,+1}+\rho^{(1)}_{-1,-1}\big].
\end{split}    
\end{equation}
Suppose, for the sake of contradiction, the statement is false and let us assume that 
\begin{equation}\label{inequality equations}
\begin{split}
\mathrm{Tr}\big[\big(\mathcal{B}^{(1)}_{+1,+1}+\mathcal{B}^{(1)}_{+1,-1}\big)\big(\rho^{(1)}_{+1,+1}+\rho^{(1)}_{+1,-1}\big)\big]< \mathrm{Tr}\big[\rho^{(1)}_{+1,+1}+\rho^{(1)}_{+1,-1}\big]
&\\\mathrm{Tr}\big[\big(\mathcal{B}^{(1)}_{-1,+1}+\mathcal{B}^{(1)}_{-1,-1}\big)\big(\rho^{(1)}_{-1,+1}+\rho^{(1)}_{-1,-1}\big)\big]< \mathrm{Tr}\big[\rho^{(1)}_{-1,+1}+\rho^{(1)}_{-1,-1}\big].
\end{split}
\end{equation}

Adding both the equations in Eq. \eqref{inequality equations}, we would arrive at 
\begin{equation}
\mathrm{Tr}\big[\big(\mathcal{B}^{(1)}_{+1,+1}+\mathcal{B}^{(1)}_{+1,-1}\big)\big(\rho^{(1)}_{+1,+1}+\rho^{(1)}_{+1,-1}\big)\big]+\mathrm{Tr}\big[\big(\mathcal{B}^{(1)}_{-1,+1}+\mathcal{B}^{(1)}_{-1,-1}\big)\big(\rho^{(1)}_{-1,+1}+\rho^{(1)}_{-1,-1}\big)\big]<\mathrm{Tr}(\rho_B)=1
\end{equation}
which contradicts that $\lambda_1+\lambda_2=1$. Therefore, from Eq.\eqref{eq12}, we can infer that $\text{supp}\big(\rho^{(1)}_{-1,+1}\big)\cup \text{supp}\big(\rho^{(1)}_{-1,-1}\big)$ and $\text{supp}\big(\rho^{(1)}_{+1,+1}\big)\cup \text{supp}\big(\rho^{(1)}_{+1,-1}\big)$ are orthogonal subspaces which implies that, 
\begin{equation}\label{pairwise1}
\begin{split}   \mathbbm{I}^{(1)}_{+1,+1}\cdot\mathbbm{I}^{(1)}_{-1,+1}=\mathbbm{I}^{(1)}_{+1,+1}\cdot\mathbbm{I}^{(1)}_{-1,-1}
=\mathbbm{I}^{(1)}_{+1,-1}\cdot\mathbbm{I}^{(1)}_{-1,+1}=\mathbbm{I}^{(1)}_{+1,-1}\cdot\mathbbm{I}^{(1)}_{-1,-1}=0
\end{split}
\end{equation}
and, moreover
\begin{equation}\label{eq17}
\mathcal{B}^{(1)}_{+1,+1}+\mathcal{B}^{(1)}_{+1,-1}= \mathbbm{I}^{(1)}_{+1,+1}+\mathbbm{I}^{(1)}_{+1,-1}.
\end{equation}
Combining this with the fact that $\sum_{b_1,b_2}\mathcal{B}^{(y)}_{b_1,b_2}=\mathbbm{I}_B \text{ }\forall y$ and Eq.\eqref{eq17}, we have 
\begin{equation}
\mathcal{B}^{(1)}_{-1,+1}+\mathcal{B}^{(1)}_{-1,-1}= \mathbbm{I}^{(1)}_{-1,+1}+\mathbbm{I}^{(1)}_{-1,-1}.
\end{equation}
A similar calculation from the second term in the operator equation of $\mathcal{M}$ in Eq. \eqref{bell operator}, i.e., $\mathrm{Tr}(\mathcal{B}^{(2)}_1\rho^{(1)}_2)=1$ gives us the following results
\begin{equation}\label{pairwise2}
\begin{split}
\mathbbm{I}^{(1)}_{+1,+1}\cdot\mathbbm{I}^{(1)}_{+1,-1}=\mathbbm{I}^{(1)}_{+1,+1}\cdot\mathbbm{I}^{(1)}_{-1,-1}=\mathbbm{I}^{(1)}_{-1,+1}\cdot\mathbbm{I}^{(1)}_{+1,-1}=\mathbbm{I}^{(1)}_{-1,+1}\cdot\mathbbm{I}^{(1)}_{-1,-1}=0
\end{split}
\end{equation}
and it follows from Eq.\eqref{reduced state equation} and the pairwise orthogonal relations in Eq.(\ref{pairwise1}) and Eq.(\ref{pairwise2}) that $\sum_{a_1,a_2}\mathbbm{I}^{(x)}_{a_1,a_2}=\mathbbm{I}_B\text{ }  \forall x$ by the same argument applied to $x=2$ and $x=3$.
Analogously, we can arrive at the following equations
\begin{equation}
\begin{split}
\mathcal{B}^{(2)}_{+1,+1}+\mathcal{B}^{(2)}_{+1,-1}= \mathbbm{I}^{(1)}_{+1,+1}+\mathbbm{I}^{(1)}_{-1,+1},\qquad
\mathcal{B}^{(2)}_{-1,+1}+\mathcal{B}^{(2)}_{-1,-1}= \mathbbm{I}^{(1)}_{+1,-1}+\mathbbm{I}^{(1)}_{-1,-1}.
\end{split}     
\end{equation}
Similarly, a calculation from the third term in the operator equation of $\mathcal{M}$ in Eq. \eqref{bell operator}, i.e., $\mathrm{Tr}(\mathcal{B}^{(3)}_1\rho^{(1)}_3)=1$ shows that
\begin{equation}
\begin{split}
\mathbbm{I}^{(1)}_{+1,+1}\cdot\mathbbm{I}^{(1)}_{+1,-1}=\mathbbm{I}^{(1)}_{+1,+1}\cdot\mathbbm{I}^{(1)}_{-1,+1}
=\mathbbm{I}^{(1)}_{-1,-1}\cdot\mathbbm{I}^{(1)}_{+1,-1}=\mathbbm{I}^{(1)}_{-1,-1}\cdot\mathbbm{I}^{(1)}_{-1,+1}=0
\end{split}
\end{equation}
and 
\begin{equation}
\begin{split}
\mathcal{B}^{(3)}_{+1,+1}+\mathcal{B}^{(3)}_{+1,-1}= \mathbbm{I}^{(1)}_{+1,+1}+\mathbbm{I}^{(1)}_{-1,-1},\qquad
\mathcal{B}^{(3)}_{-1,+1}+\mathcal{B}^{(3)}_{-1,-1}= \mathbbm{I}^{(1)}_{-1,+1}+\mathbbm{I}^{(1)}_{+1,-1}.
\end{split}     
\end{equation}
These earlier computations will be instrumental in establishing one of the target equations i.e., $\prod_y\mathcal{B}_1^{(y)}=\mathbbm{I}$. So,
\begin{equation}
\resizebox{0.9\textwidth}{!}{$\displaystyle
\begin{aligned}
\prod_y\mathcal{B}_1^{(y)}
&=[(\mathbbm{I}^{(1)}_{+1,+1}+\mathbbm{I}^{(1)}_{+1,-1})-(\mathbbm{I}^{(1)}_{-1,+1}+\mathbbm{I}^{(1)}_{-1,-1})][(\mathbbm{I}^{(1)}_{+1,+1}+\mathbbm{I}^{(1)}_{-1,+1})-(\mathbbm{I}^{(1)}_{+1,-1}+\mathbbm{I}^{(1)}_{-1,-1})][(\mathbbm{I}^{(1)}_{+1,+1}+\mathbbm{I}^{(1)}_{-1,-1})-(\mathbbm{I}^{(1)}_{-1,+1}+\mathbbm{I}^{(1)}_{+1,-1})]\\
&=\mathbbm{I}^{(1)}_{+1,+1}+\mathbbm{I}^{(1)}_{+1,-1}+\mathbbm{I}^{(1)}_{-1,+1}+\mathbbm{I}^{(1)}_{-1,-1}=\mathbbm{I}_B.
\end{aligned}$}
\end{equation}
Similarly, we can also show that $\prod_y\mathcal{B}_2^{(y)}=\mathbbm{I}_B$ from $\mathrm{Tr}(\mathcal{B}_{2}^{(1)} \rho_{1}^{(2)})=\mathrm{Tr}(\mathcal{B}_{2}^{(2)} \rho_{2}^{(2)})=\mathrm{Tr}(\mathcal{B}_{2}^{(3)} \rho_{3}^{(2)})=1$. Again, from the relation, $\mathrm{Tr}(\mathcal{B}_{3}^{(1)} \rho_{1}^{(3)})=1$, it follows
\begin{equation}
\begin{split}
\mathbbm{I}^{(3)}_{+1,+1}\cdot\mathbbm{I}^{(3)}_{-1,+1}=\mathbbm{I}^{(3)}_{+1,+1}\cdot\mathbbm{I}^{(3)}_{-1,-1}
=\mathbbm{I}^{(3)}_{+1,-1}\cdot\mathbbm{I}^{(3)}_{-1,+1}=\mathbbm{I}^{(3)}_{+1,-1}\cdot\mathbbm{I}^{(3)}_{-1,-1}=0
\end{split}
\end{equation}
and 
\begin{equation}
\begin{split}
\mathcal{B}^{(1)}_{+1,+1}+\mathcal{B}^{(1)}_{-1,-1}= \mathbbm{I}^{(3)}_{+1,+1}+\mathbbm{I}^{(3)}_{+1,-1},\qquad
\mathcal{B}^{(1)}_{+1,-1}+\mathcal{B}^{(1)}_{-1,+1}= \mathbbm{I}^{(3)}_{-1,+1}+\mathbbm{I}^{(3)}_{-1,-1}.
\end{split}     
\end{equation}
Also from the relation $\mathrm{Tr}(\mathcal{B}_{3}^{(2)} \rho_{2}^{(3)})=1$, we can draw analogous conclusions
\begin{equation}
\begin{split}
\mathbbm{I}^{(3)}_{+1,+1}\cdot\mathbbm{I}^{(3)}_{+1,-1}=\mathbbm{I}^{(3)}_{+1,+1}\cdot\mathbbm{I}^{(3)}_{-1,-1}
=\mathbbm{I}^{(3)}_{-1,+1}\cdot\mathbbm{I}^{(3)}_{+1,-1}=\mathbbm{I}^{(3)}_{-1,+1}\cdot\mathbbm{I}^{(3)}_{-1,-1}=0
 \end{split}
\end{equation}
and 
\begin{equation}
\begin{split}
\mathcal{B}^{(2)}_{+1,+1}+\mathcal{B}^{(2)}_{-1,-1}= \mathbbm{I}^{(3)}_{+1,+1}+\mathbbm{I}^{(3)}_{-1,+1},\quad
\mathcal{B}^{(2)}_{+1,-1}+\mathcal{B}^{(2)}_{-1,+1}= \mathbbm{I}^{(3)}_{+1,-1}+\mathbbm{I}^{(3)}_{-1,-1}.
\end{split}     
\end{equation}
Finally, the ninth term, $\mathrm{Tr}(\mathcal{B}_{3}^{(3)} \rho_{4}^{(3)})=1$ shows that
\begin{equation}
\begin{split}
\mathbbm{I}^{(3)}_{+1,+1}\cdot\mathbbm{I}^{(3)}_{+1,-1}=\mathbbm{I}^{(3)}_{+1,+1}\cdot\mathbbm{I}^{(3)}_{-1,+1}
=\mathbbm{I}^{(3)}_{-1,-1}\cdot\mathbbm{I}^{(3)}_{+1,-1}=\mathbbm{I}^{(3)}_{-1,-1}\cdot\mathbbm{I}^{(3)}_{-1,+1}=0
\end{split}
\end{equation}
and 
\begin{equation}
\begin{split}
\mathcal{B}^{(3)}_{+1,+1}+\mathcal{B}^{(3)}_{-1,-1}= \mathbbm{I}^{(3)}_{+1,-1}+\mathbbm{I}^{(3)}_{-1,+1},\qquad
\mathcal{B}^{(3)}_{+1,-1}+\mathcal{B}^{(3)}_{-1,+1}= \mathbbm{I}^{(3)}_{+1,+1}+\mathbbm{I}^{(3)}_{-1,-1}.
\end{split}     
\end{equation}
These results imply that $\prod_y\mathcal{B}_3^{(y)}=-\mathbbm{I}_B$. Analogously, we can say that,  $\prod_{x=1,2,3}\mathcal{A}_k^{(x)}=\mathbbm{I}_A$ for $k\in\{1,2\}$ and $\mathcal{A}_3^{(1)}.\mathcal{A}_3^{(2)}.\mathcal{A}_4^{(3)}=\mathbbm{I}$.
By the results of \cite{PhysRevLett.132.140201}, there exist unitary operators ${U}_A$ and ${U}_B$ under whose effect, the tabulated observables belonging to Alice and Bob transforms into 
\[
\begin{array}{c|ccc|c}
 & y=1 & y=2 & y=3 & \\ \hline
x=1 &
\mathbbm{I}\otimes Z\otimes\mathbbm{I}
&
X\otimes\mathbbm{I}\otimes\mathbbm{I}
&
X\otimes Z\otimes\mathbbm{I} &
\mathbbm{I}
\\[2mm]
x=2 &
Z\otimes\mathbbm{I}\otimes\mathbbm{I}
&
\mathbbm{I}\otimes X\otimes\mathbbm{I}
&
Z\otimes X\otimes\mathbbm{I} &
\mathbbm{I}
\\[2mm]
x=3 &
Z\otimes Z\otimes\mathbbm{I}
&
X\otimes X\otimes\mathbbm{I}
&
Y\otimes Y\otimes\mathbbm{I}
&-\mathbbm{I}
\\ \hline
&
\mathbbm{I} &
\mathbbm{I} &
\mathbbm{I} &
\prod
\end{array}.
\]
This table is equivalent to the Peres--Mermin square as stated in Table~\ref{tab:pm_square}.

\subsection{Self-testing of the state}
We know that the unknown state $\ket{\psi_{AB}}$ lives in a composite Hilbert space of Alice and Bob, i.e., $\ket{\psi_{AB}}\in\mathcal{H}_A\otimes\mathcal{H}_B$, where $\mathcal{H}_A=\mathbb{C}^{2}_A\otimes\mathbb{C}^{2}_A\otimes\mathcal{H}^{\text{aux}}_A$ and $\mathcal{H}_B=\mathbb{C}^{2}_{B}\otimes\mathbb{C}^{2}_B\otimes\mathcal{H}^{\text{aux}}_B$, and $\mathcal{H}^{\text{aux}}_A$ and $\mathcal{H}^{\text{aux}}_B$ are the respective auxiliary parts. Under the action of the local unitaries, the state takes the form
\begin{equation}\label{state psi}
{U}_A\otimes {U}_B\ket{\psi_{AB}}=\sum_{\alpha,\beta,\gamma,\delta}a_{\alpha,\beta,\gamma,\delta}\ket{\alpha\beta\gamma\delta}\ket{\psi_{\alpha\beta\gamma\delta}}.
\end{equation}
where  $\alpha,\beta\in\{0,1\}$ label Alice's qubits $1$ and $3$, and
$\gamma,\delta\in\{0,1\}$ label Bob's qubits $2$ and $4$. Taking into account the fact that the measurements are self-tested and $\bra{\psi_{AB}}\mathcal{A}^{(1)}_1\otimes\mathcal{B}^{(1)}_1\ket{\psi_{AB}}=1$ implies that
\begin{equation}\label{correlation first term}
\mathcal{A}^{(1)}_1\otimes\mathcal{B}^{(1)}_1\ket{\psi_{AB}}=\ket{\psi_{AB}}.
\end{equation}
Applying the local unitaries to both sides, Eq. \eqref{correlation first term} can be rewritten as, 
\begin{equation}
\begin{split}
\left[
\left(U_A\mathcal{A}^{(1)}_1U_A^\dagger\right)
\otimes
\left(U_B\mathcal{B}^{(1)}_1U_B^\dagger\right)
\right]
\left(U_A\otimes U_B\right)|\psi_{AB}\rangle =
\left(U_A\otimes U_B\right)|\psi_{AB}\rangle .
\end{split}
\end{equation}
Substituting Eq. \eqref{state psi} into the above expression yields
\begin{equation}
\begin{split}
(\mathbbm{I}\otimes{Z})\otimes(\mathbbm{I}\otimes{Z})\otimes\mathbbm{I}_A\otimes\mathbbm{I}_B\bigg(\sum_{\alpha,\beta,\gamma,\delta}a_{\alpha\beta\gamma\delta}\ket{\alpha\beta\gamma\delta}\ket{\psi_{\alpha\beta\gamma\delta}}\bigg)=\sum_{\alpha,\beta,\gamma,\delta}a_{\alpha\beta\gamma\delta}\ket{\alpha\beta\gamma\delta}\ket{\psi_{\alpha\beta\gamma\delta}}.
\end{split}
\end{equation}
This implies that 
\begin{equation}
\begin{split}\label{first set}
a_{0001}
= a_{0011}
= a_{0100}
= a_{1100}=a_{1001}
= a_{0110}
= a_{1110}
= a_{1011}=0
\end{split}
\end{equation}
Similarly,  $\bra{\psi_{AB}}\mathcal{A}^{(3)}_1\otimes\mathcal{B}^{(1)}_3\ket{\psi_{AB}}=1$ implies that
\begin{equation}\label{second set}
a_{1000}
= a_{0010}
= a_{1101}
= a_{0111}
= 0.
\end{equation}
Moreover, $\bra{\psi_{AB}}\mathcal{A}^{(1)}_2\otimes\mathcal{B}^{(2)}_1\ket{\psi_{AB}}=1$ and $\bra{\psi_{AB}}\mathcal{A}_{2}^{(2)}\otimes\mathcal{B}_{2}^{(2)}\ket{\psi_{AB}}=1$ further show that
\begin{equation}\label{third set}
\begin{split}
a_{0000}\ket{\psi_{0000}}=a_{1010}\ket{\psi_{1010}}=a_{0101}\ket{\psi_{0101}}
=a_{1111}\ket{\psi_{1111}}=\ket{v}
\end{split}
\end{equation}
and hence
\begin{equation}
U_A\otimes U_B\ket{\psi_{AB}}=(\ket{0000}+\ket{0101}+\ket{1010}+\ket{1111})
\otimes\ket{v}
\end{equation}
Combining Eqs.~\eqref{first set}, \eqref{second set} and \eqref{third set}, since $\ket{\psi_{AB}}$ is normalised, $4\|v\|^{2}=1$, and setting
$\ket{\mathrm{aux}}=2\ket{v}$, it follows that the shared state is locally equivalent to the maximally entangled state in $\mathbb{C}^4\otimes\mathbb{C}^4$ i.e., $\frac{1}{\sqrt{2}}[\ket{00}_{12}+\ket{11}_{12}]\otimes\frac{1}{\sqrt{2}}[\ket{00}_{34}+\ket{11}_{34}]\otimes\ket{\mathrm{aux}}$ and hence the state is certified.

\section{Self-testing of all two-qubit Pauli observables}
\label{proof of lemma 2}
Let us recall the Peres--Mermin square tables for Alice and Bob, with Alice's inputs $x\in\{3,4,5\}$ and Bob's $y\in\{1,4,5\}$.
\[
\resizebox{0.7\columnwidth}{!}{$
\begin{array}{c|ccc|c}
 & y=4 & y=1 & y=5 & \\ \hline
x=4 & \mathcal{A}_3^{(4)} & \mathcal{A}_1^{(4)} & \mathcal{A}_2^{(4)} & \mathbbm{I} \\[1mm]
x=5 & \mathcal{A}_3^{(5)} & \mathcal{A}_1^{(5)} & \mathcal{A}_2^{(5)} & \mathbbm{I} \\[1mm]
x=3 & Y\otimes Y\otimes\mathbbm{I} & Z\otimes Z\otimes\mathbbm{I} & X\otimes X\otimes\mathbbm{I} & -\mathbbm{I} \\ \hline
 & \mathbbm{I} & \mathbbm{I} & \mathbbm{I} & \prod
\end{array}
\qquad
\begin{array}{c|ccc|c}
 & y=4 & y=1 & y=5 & \\ \hline
x=4 & \mathcal{B}_1^{(4)} & \mathbbm{I}\otimes Z\otimes\mathbbm{I} & \mathcal{B}_1^{(5)} & \mathbbm{I} \\[1mm]
x=5 & \mathcal{B}_2^{(4)} & Z\otimes\mathbbm{I}\otimes\mathbbm{I} & \mathcal{B}_2^{(5)} & \mathbbm{I} \\[1mm]
x=3 & \mathcal{B}_3^{(4)} & Z\otimes Z\otimes\mathbbm{I} & \mathcal{B}_3^{(5)} & -\mathbbm{I} \\ \hline
 & \mathbbm{I} & \mathbbm{I} & \mathbbm{I} & \prod
\end{array}
$}
\]
From now on, we shall denote $\ket{\psi'_{AB}}\otimes\ket{\mathrm{aux}}$ as $\ket{\psi}$. The perfect correlations $\bra{\psi}\mathcal{A}^{(3)}_4 \otimes \mathcal{B}^{(4)}_3\ket{\psi}=\bra{\psi}\mathcal{A}^{(3)}_2 \otimes \mathcal{B}^{(5)}_3\ket{\psi}=\bra{\psi}\mathcal{A}^{(4)}_1 \otimes \mathcal{B}^{(1)}_1\ket{\psi}=\bra{\psi}\mathcal{A}^{(5)}_1 \otimes \mathcal{B}^{(1)}_2\ket{\psi}=1$ imply that  $\mathcal{A}^{(4)}_1=\mathbbm{I}\otimes Z \otimes \mathbbm{I}$, $\mathcal{A}^{(5)}_1=Z \otimes \mathbbm{I} \otimes \mathbbm{I}$, $\mathcal{B}^{(5)}_3=X \otimes X \otimes \mathbbm{I}$ and $\mathcal{B}^{(4)}_3=Y\otimes Y\otimes \mathbbm{I}$ on the support of Alice's and Bob's reduced states.
The Peres--Mermin squares take the form as shown below.
\[
\resizebox{0.8\columnwidth}{!}{$
\begin{array}{c|ccc|c}
 & y=4 & y=1 & y=5 & \\ \hline
x=4 & \mathcal{A}_3^{(4)} & \mathbbm{I}\otimes Z\otimes\mathbbm{I} & \mathcal{A}_2^{(4)} & \mathbbm{I} \\[1mm]
x=5 & \mathcal{A}_3^{(5)} & Z\otimes\mathbbm{I}\otimes\mathbbm{I} & \mathcal{A}_2^{(5)} & \mathbbm{I} \\[1mm]
x=3 & Y\otimes Y\otimes\mathbbm{I} & Z\otimes Z\otimes\mathbbm{I} & X\otimes X\otimes\mathbbm{I} & -\mathbbm{I} \\ \hline
 & \mathbbm{I} & \mathbbm{I} & \mathbbm{I} & \prod
\end{array}
\qquad
\begin{array}{c|ccc|c}
 & y=4 & y=1 & y=5 & \\ \hline
x=4 & \mathcal{B}_1^{(4)} & \mathbbm{I}\otimes Z\otimes\mathbbm{I} & \mathcal{B}_1^{(5)} & \mathbbm{I} \\[1mm]
x=5 & \mathcal{B}_2^{(4)} & Z\otimes\mathbbm{I}\otimes\mathbbm{I} & \mathcal{B}_2^{(5)} & \mathbbm{I} \\[1mm]
x=3 & Y\otimes Y\otimes\mathbbm{I} & Z\otimes Z\otimes\mathbbm{I} & X\otimes X\otimes\mathbbm{I} & -\mathbbm{I} \\ \hline
 & \mathbbm{I} & \mathbbm{I} & \mathbbm{I} & \prod
\end{array}
$}
\]
The properties of a Peres--Mermin square will be useful to self-test the other observables. Note that the two squares now agree in all five certified cells; only the four entries in columns $y=4 \text{ and } 5$ remain to be determined on each side. Since the observables in each row and each column mutually commute, the operator $\mathcal{A}_3^{(4)}$ that commutes with $\mathcal{A}_4^{(3)}$ and $\mathcal{A}_1^{(4)}$ can, up to unitary equivalence, be expressed in the most general form as
\begin{equation}
\begin{split}
{U}_{A}\mathcal{A}_3^{(4)}{U}_{A}^\dag=\mathbbm{I}\otimes\mathbbm{I}\otimes A_1'+Y \otimes\mathbbm{I}\otimes A_2'+X \otimes Z\otimes A_3'+Z \otimes Z\otimes A_4',
\end{split}    
\end{equation}
where the primed operators act on the auxiliary systems. Moreover, the most general observable $\mathcal{A}_2^{(4)}$ that commutes with 
$\mathcal{A}_1^{(4)}$ and $\mathcal{A}_2^{(3)}$, which are given by $
{U}_{A}\mathcal{A}_1^{(4)}{U}_{A}^\dag = \mathbbm{I} \otimes Z \otimes \mathbbm{I}
\text{ and }
{U}_{A}\mathcal{A}_2^{(3)}{U}_{A}^\dag = X \otimes X \otimes \mathbbm{I}$,
respectively, is of the form
\begin{equation}
\begin{split}
{U}_{A}\mathcal{A}_2^{(4)}{U}_{A}^\dag= \mathbbm{I}\otimes\mathbbm{I}\otimes A_1''+X \otimes\mathbbm{I}\otimes A_2''+Y\otimes Z\otimes A_3''+Z \otimes Z\otimes A_4'',
\end{split}
\end{equation}
where the double primed operators act on the auxiliary system.

As previously established, attaining the maximal value of $\beta_3=\beta_{3Q}=9$ certifies that the observables implemented by Alice and Bob form a Peres--Mermin square. Now, let us recall the third set of Peres--Mermin squares as shown below.
\[
\resizebox{0.7\columnwidth}{!}{$
\begin{array}{c|ccc|c}
 & y=6 & y=1 & y=7 & \\ \hline
x=2 & \mathbbm{I}\otimes X\otimes\mathbbm{I} & Z\otimes\mathbbm{I}\otimes\mathbbm{I} & Z\otimes X\otimes\mathbbm{I} & \mathbbm{I} \\[1mm]
x=4 & \mathcal{A}_3^{(4)} & \mathcal{A}_1^{(4)} & \mathcal{A}_2^{(4)} & \mathbbm{I} \\[1mm]
x=6 & \mathcal{A}_2^{(6)} & \mathcal{A}_1^{(6)} & \mathcal{A}_3^{(6)} & \mathbbm{I} \\ \hline
 & \mathbbm{I} & \mathbbm{I} & -\mathbbm{I} & \prod
\end{array}
\qquad
\begin{array}{c|ccc|c}
 & y=6 & y=1 & y=7 & \\ \hline
x=2 & \mathcal{B}_2^{(6)} & Z\otimes\mathbbm{I}\otimes\mathbbm{I} & \mathcal{B}_2^{(7)} & \mathbbm{I} \\[1mm]
x=4 & \mathcal{B}_1^{(6)} & \mathbbm{I}\otimes Z\otimes\mathbbm{I} & \mathcal{B}_1^{(7)} & \mathbbm{I} \\[1mm]
x=6 & \mathcal{B}_3^{(6)} & Z\otimes Z\otimes\mathbbm{I} & \mathcal{B}_4^{(7)} & \mathbbm{I} \\ \hline
 & \mathbbm{I} & \mathbbm{I} & -\mathbbm{I} & \prod
\end{array}
$}
\]
The correlations $\bra{\psi}\mathcal{A}_1^{(4)}\otimes\mathcal{B}_1^{(1)}\ket{\psi}=\bra{\psi}\mathcal{A}_1^{(6)}\otimes\mathcal{B}_3^{(1)}\ket{\psi}=\bra{\psi} \mathcal{A}_2^{(2)}\otimes \mathcal{B}_{2}^{(6)}\ket{\psi}=\bra{\psi}\mathcal{A}_3^{(2)}\otimes \mathcal{B}_{2}^{(7)}\ket{\psi}=1$ force the observables $\mathcal{A}_1^{(4)}$, $\mathcal{A}_1^{(6)}$, $\mathcal{B}_{2}^{(6)}$ and $\mathcal{B}_{2}^{(7)}$ to be locally unitarily equivalent to $\mathbbm{I}\otimes Z \otimes \mathbbm{I}$, $Z \otimes Z \otimes \mathbbm{I}$, $\mathbbm{I}\otimes X \otimes \mathbbm{I}$ and $Z \otimes X \otimes \mathbbm{I}$ respectively. Hence the above Peres--Mermin squares take the following form.
\[
\resizebox{0.8\columnwidth}{!}{$
\begin{array}{c|ccc|c}
 & y=6 & y=1 & y=7 & \\ \hline
x=2 & \mathbbm{I}\otimes X\otimes\mathbbm{I} & Z\otimes\mathbbm{I}\otimes\mathbbm{I} & Z\otimes X\otimes\mathbbm{I} & \mathbbm{I} \\[1mm]
x=4 & \mathcal{A}_3^{(4)} & \mathbbm{I}\otimes Z\otimes\mathbbm{I} & \mathcal{A}_2^{(4)} & \mathbbm{I} \\[1mm]
x=6 & \mathcal{A}_2^{(6)} & Z\otimes Z\otimes\mathbbm{I} & \mathcal{A}_3^{(6)} & \mathbbm{I} \\ \hline
 & \mathbbm{I} & \mathbbm{I} & -\mathbbm{I} & \prod
\end{array}
\qquad
\begin{array}{c|ccc|c}
 & y=6 & y=1 & y=7 & \\ \hline
x=2 & \mathbbm{I}\otimes X\otimes\mathbbm{I} & Z\otimes\mathbbm{I}\otimes\mathbbm{I} & Z\otimes X\otimes\mathbbm{I} & \mathbbm{I} \\[1mm]
x=4 & \mathcal{B}_1^{(6)} & \mathbbm{I}\otimes Z\otimes\mathbbm{I} & \mathcal{B}_1^{(7)} & \mathbbm{I} \\[1mm]
x=6 & \mathcal{B}_3^{(6)} & Z\otimes Z\otimes\mathbbm{I} & \mathcal{B}_4^{(7)} & \mathbbm{I} \\ \hline
 & \mathbbm{I} & \mathbbm{I} & -\mathbbm{I} & \prod
\end{array}
$}
\]
The observable $\mathcal{A}^{(4)}_3$ lies in column $y=6$ of the third square together with $\mathcal{A}^{(2)}_2 = \mathbbm{I}\otimes X\otimes\mathbbm{I}$, and observables in the same column commute,since their product is $\pm\mathbbm{I}$.So $A_3' = A_4' = 0$ and the observable $\mathcal{A}_3^{(4)}$ reduces to
\begin{equation}
U_{A}\mathcal{A}_3^{(4)}U_{A}^\dag=\mathbbm{I}\otimes\mathbbm{I}\otimes A_1'+Y \otimes\mathbbm{I}\otimes A_2'.
\end{equation}In a Peres--Mermin square, the product of the observables along every row and column equals 
$\pm \mathbbm{I}$ and consequently, $\mathcal{A}_3^{(4)}\mathcal{A}_1^{(4)}\mathcal{A}_2^{(4)}=\mathbbm{I}$. Substituting the corresponding observables, we obtain
\begin{equation}
(\mathbbm{I}\otimes\mathbbm{I}\otimes A_1'+Y \otimes\mathbbm{I}\otimes A_2')(\mathbbm{I}\otimes Z \otimes \mathbbm{I})(\mathbbm{I}\otimes\mathbbm{I}\otimes A_1''+X \otimes\mathbbm{I}\otimes A_2''+Y\otimes Z\otimes A_3''+Z \otimes Z\otimes A_4'')=\mathbbm{I}\otimes\mathbbm{I}\otimes\mathbbm{I}.
\end{equation}
This can be rewritten as, 
\begin{equation}
\begin{split}
&\mathbbm{I}\otimes Z\otimes (A_1'A_1'')+X\otimes Z\otimes (A_1'A_2'')+Y \otimes\mathbbm{I}\otimes (A_1'A_3'')+ Z\otimes\mathbbm{I}\otimes (A_1'A_4'')\\&
+Y\otimes Z\otimes A_2'A_1''-i Z\otimes Z\otimes A_2'A_2''+\mathbbm{I}\otimes \mathbbm{I}\otimes A_2'A_3''+ iX\otimes \mathbbm{I} \otimes A_2'A_4''=\mathbbm{I}\otimes\mathbbm{I}\otimes\mathbbm{I}
\end{split}
\end{equation}
which gives rise to the following set of equations,
\begin{equation}\label{eq:AA}
A_i'\,A_j'' = \delta_{i2}\,\delta_{j3}\,\mathbbm{I},
\qquad i\in\{1,2\},\;\; j\in\{1,2,3,4\}.
\end{equation}
From Eq.~\eqref{eq:AA}, it follows that $A_2'$ and $A_3''$ are mutual inverses. 
Taking $i=2$ with $j\neq3$ gives $A_1''=A_2''=A_4''=0$, and taking $i=1$, $j=3$ gives $A_1'=0$. Finally, the operators $\mathcal{A}_3^{(4)}$ and $\mathcal{A}_2^{(4)} $, up to some unitary transformation and complex conjugation, take the following expressions
\begin{equation}
U_A\mathcal{A}_3^{(4)}U_A^\dag=Y \otimes \mathbbm{I} \otimes A_2' \qquad U_A\mathcal{A}_2^{(4)}U_A^\dag= Y\otimes Z\otimes A_3''.
\end{equation}
Now, $\mathcal{A}_3^{(4)}$ is a $\pm1$-valued Hermitian operator such that $(\mathcal{A}_3^{(4)})^2=\mathbbm{I}$, which subsequently implies that $(A_2')^2=\mathbbm{I}$. Similarly, we can conclude that $(A_3'')^2=\mathbbm{I}$. Using this fact together with Eq.~\eqref{eq:AA}, it follows that $A_3'' = A_2'$. We denote the operator simply by $A'$, so that
\begin{equation}
{U}_A\mathcal{A}_3^{(4)}{U}_A^\dag=Y \otimes \mathbbm{I} \otimes A' \qquad {U}_A\mathcal{A}_2^{(4)}{U}_A^\dag= Y\otimes Z\otimes A'.
\end{equation}
The row wise multiplication properties of the Peres--Mermin square, allows the determination of the remaining observables on Alice's side. We know the relation, $\mathcal{A}_3^{(4)}\mathcal{A}_3^{(5)}\mathcal{A}_4^{(3)}=\mathbbm{I}\otimes\mathbbm{I}\otimes\mathbbm{I}$ and hence
\begin{equation}
(Y\otimes \mathbbm{I}\otimes A')\mathcal{A}_3^{(5)}(Y \otimes Y\otimes \mathbbm{I}) =\mathbbm{I}\otimes\mathbbm{I}\otimes\mathbbm{I}.
\end{equation}
We can conclude that $\mathcal{A}_3^{(5)}$ is mapped to $\mathbbm{I}\otimes Y\otimes A''$ where $A' A''=\mathbbm{I}$. This along with the fact that $(A')^2=(A'')^2=\mathbbm{I}$ shows that $A'=A''$. This leads us to the fact that
\begin{equation}
{U}_A\mathcal{A}_3^{(5)}{U}_A^\dag=\mathbbm{I} \otimes Y \otimes  A' \qquad {U}_A\mathcal{A}_2^{(5)}{U}_A^\dag= Z \otimes Y\otimes A'
\end{equation}
up to some complex conjugation. The properties of a Peres--Mermin square also demand that 
\begin{equation}
U_A\mathcal{A}_2^{(6)}U^\dag_A=Y\otimes X\otimes A' \qquad U_A\mathcal{A}_3^{(6)}U^\dag_A=X\otimes Y\otimes A'.
\end{equation}

We now repeat the argument on Bob's side. The observables $\mathcal{B}^{(4)}_1$ and $\mathcal{B}^{(6)}_1$ are perfectly anticorrelated with the same observable of Alice, since $\bra{\psi} \mathcal{A}^{(4)}_3\otimes \mathcal{B}^{(4)}_1\ket{\psi}=-1$ (from $\beta_2=9$) and $\bra{\psi} \mathcal{A}^{(4)}_3\otimes \mathcal{B}^{(6)}_1\ket{\psi}=-1$ (from $\beta_3=9$). Hence $(\mathbbm{I}\otimes \mathcal{B}^{(4)}_1)\ket{\psi}=-(\mathcal{A}^{(4)}_3\otimes\mathbbm{I})\ket{\psi}=(\mathbbm{I}\otimes \mathcal{B}^{(6)}_1)\ket{\psi}$, and $\mathcal{B}^{(4)}_1=\mathcal{B}^{(6)}_1$ on the support of $\rho_B$. Consequently $\mathcal{B}^{(4)}_1$ commutes with $\mathcal{B}^{(4)}_3$ (context $y=4$), with $\mathcal{B}^{(1)}_1$ (row relation in $x=4$), and with $\mathcal{B}^{(6)}_2$ (context $y=6$). The first two conditions restrict it to $\mathrm{span}\{\mathbbm{I}\otimes\mathbbm{I},Y\otimes\mathbbm{I},X\otimes Z,Z\otimes Z\}\otimes\mathcal{L}(\mathcal{H}_{B'})$, and the third removes the last two terms,
\begin{equation}
U_B\mathcal{B}^{(4)}_1U_B^\dagger=\mathbbm{I}\otimes\mathbbm{I}\otimes B'_1+Y\otimes\mathbbm{I}\otimes B'_2 .
\end{equation}
Similarly, $\mathcal{B}^{(5)}_1$ commutes with $\mathcal{B}^{(1)}_1$ and $\mathcal{B}^{(5)}_3$, so it lies in $\mathrm{span}\{\mathbbm{I}\otimes\mathbbm{I},X\otimes\mathbbm{I},Y\otimes Z,Z\otimes Z\}\otimes\mathcal{L}(\mathcal{H}_{B'})$. The row relation $\mathcal{B}^{(4)}_1\mathcal{B}^{(1)}_1\mathcal{B}^{(5)}_1=\mathbbm{I}$ leads to
\begin{equation}
U_B\mathcal{B}^{(4)}_1U_B^\dagger=Y\otimes\mathbbm{I}\otimes B',\qquad U_B\mathcal{B}^{(5)}_1U_B^\dagger=Y\otimes Z\otimes B',
\end{equation}
with $B'$ Hermitian and $B'^2=\mathbbm{I}$. The context relations then fix the remaining observables
\begin{equation}
\begin{split}
U_B\mathcal{B}^{(4)}_2U_B^\dagger=\mathbbm{I}\otimes Y\otimes B', \qquad\;\; U_B\mathcal{B}^{(5)}_2U_B^\dagger=Z\otimes Y\otimes B',\\
U_B\mathcal{B}^{(6)}_3U_B^\dagger=Y\otimes X\otimes B', \qquad U_B\mathcal{B}^{(7)}_4U_B^\dagger=X\otimes Y\otimes B',
\end{split}
\end{equation}
where we used the context $y=6$, $\mathcal{B}^(6)_3 = \mathcal{B}^(6)_1 \mathcal{B}^(6)_2$, and the row relation $x=6$, $\mathcal{B}^(7)_4 = \mathcal{B}^(1)_3 \mathcal{B}^(6)_3$.

Finally, the perfect anticorrelation $\bra{\psi} \mathcal{A}^{(4)}_3\otimes \mathcal{B}^{(4)}_1\ket{\psi}=-1$ gives $(\mathcal{A}^{(4)}_3\otimes\mathbbm{I})\ket{\psi}=-(\mathbbm{I}\otimes \mathcal{B}^{(4)}_1)\ket{\psi}$. Inserting the above forms and using $(Y\otimes\mathbbm{I})\ket{\psi'_{AB}}=-(\mathbbm{I}\otimes Y)\ket{\psi'_{AB}}$, the two-qubit factors on both sides coincide, and we obtain
\begin{equation}\label{eq:auxrel}
(A'\otimes\mathbbm{I})\ket{\mathrm{aux}}=(\mathbbm{I}\otimes B')\ket{\mathrm{aux}}, \implies  \bra{\text{aux}}A'\otimes B'\ket{\mathrm{aux}}=1 .
\end{equation}
In particular $(A'_\pm\otimes B'_\mp)\ket{\mathrm{aux}}=0$ where $A'_\pm=(\mathbbm{I}\pm A')/2$ and similarly for Bob.

\section{Self-testing of extremal rank-one POVMs}\label{extremalpovms}
Any POVM element acting on an $n$-qubit system can be expanded in the
$n$-qubit Pauli operator basis. In particular, for a POVM
$\{n_a\}$ we can write $n_a= r_a^\mu P_\mu$, where $P_\mu$ are the $4^n$ $n$-qubit Pauli operators (including the identity) and repeated Greek indices are summed over.  Following the tomographic argument of \cite{PhysRevResearch.2.042028}, we generalize the reconstruction to the two-qubit Pauli basis. Since the two Bell pairs provide an invertible correlation map for the complete two-qubit Pauli basis, the 16 coefficients \(r_a^{\mu\nu}\) are uniquely determined by the observed correlations. For a POVM $\{n_a\}$ acting on a two-qubit system, we can decompose it as 
\begin{equation}
n_a=r^{\mu\nu}_a\sigma_\mu\otimes\sigma_\nu.
\end{equation}
The self-testing of two Bell pairs and all two-qubit Pauli observables allows us to find out the coefficients $r^{\mu\nu}_a$. For that, we can rewrite the correlation 
\begin{equation}
\left\langle N_a \otimes B_{\mu\nu} \right\rangle_{\ket{\psi'_{AB}}\otimes\ket{\mathrm{aux}}}
=\left\langle n_a \otimes \sigma_\mu \otimes \sigma_\nu \right\rangle_{\ket{\psi'_{AB}}},
\end{equation}as 
\begin{equation}
\langle n_a\otimes \sigma_\rho\otimes\sigma_\chi\rangle=r_a^{\mu\nu}\langle\sigma_\mu\otimes\sigma_\rho\rangle_{\ket{\phi_+}}\langle\sigma_\nu\otimes\sigma_\chi\rangle_{\ket{\phi_+}}.
\end{equation}
Now, let us define $\eta_{\mu\rho}=\langle\sigma_\mu\otimes\sigma_\rho\rangle_{\ket{\phi_+}}$ and similarly $\eta_{\nu\chi}$. These denote the components of a matrix that can be directly obtained from the Pauli decomposition of the maximally entangled Bell pair $\ket{\phi_+}=\frac{1}{\sqrt{2}}(\ket{00}+\ket{11}).$ The correlations uniquely determine the coefficients $r_a^{\mu\nu}$ and hence the POVM elements $n_a$, since the determinants of the matrices $\eta_{\mu\rho}$ and $\eta_{\nu\chi}$ are equal to $-1$ and consequently they are invertible. We can reconstruct the operators $n_a$ from the observed
correlations as
\begin{equation}\label{alpha_a}
n_a = \,
\sigma^\rho \otimes \sigma^\chi
\langle n_a \otimes \sigma_\rho \otimes \sigma_\chi \rangle _{\ket{\psi'_{AB}}}.
\end{equation}
where $\sigma^\rho\otimes \sigma^\chi$ is defined through the relation
$\eta_{\mu\rho}\,\eta_{\nu\chi}\,
\sigma^\rho \otimes \sigma^\chi
=
\sigma_\mu \otimes \sigma_\nu.
$ Since the correlations in Eq.~\eqref{alpha_a} match those obtained from $N_a$ and $B_{\rho\chi}$ in Eq.~\eqref{correlation}, we can equivalently re-express $n_a$ as
\begin{equation}
n_a= \sigma^\rho \otimes \sigma^\chi\left\langle N_a \otimes B_{\rho\chi} \right\rangle_{\ket{\psi'_{AB}}\otimes\ket{\mathrm{aux}}}.
\end{equation}
We note that $N_a$ can be decomposed as
\begin{equation}
N_a = \sigma_\mu\otimes \sigma_\nu \otimes N'^{\mu\nu}_a,
\end{equation}
and that $B_{\rho\chi}$ can be written in the form
\begin{equation}
B_{\rho\chi} = \sigma_\rho\otimes\sigma_\chi \otimes B'_{+} + \sigma_\rho^*\otimes\sigma_\chi^{*} \otimes B'_{-},
\end{equation}
where $B_+'$ and $B_-'$ are projectors onto the $\pm1$ eigenspaces of $B'$. Following this, we can write
\begin{equation}
\begin{split}
n_a=\sigma^\rho \otimes \sigma^\chi\langle\sigma_\mu\otimes \sigma_\rho\rangle_{\ket{\phi_+}}\langle \sigma_\nu \otimes \sigma_\chi \rangle_{\ket{\phi_+}}\langle N'^{\mu\nu}_a \otimes B'_+\rangle_{\ket{\mathrm{aux}}}+\sigma^\rho \otimes \sigma^\chi\langle\sigma_\mu\otimes \sigma^*_\rho\rangle_{\ket{\phi_+}}\langle \sigma_\nu \otimes \sigma^*_\chi \rangle_{\ket{\phi_+}}\langle N'^{\mu\nu}_a \otimes B'_-\rangle_{\ket{\mathrm{aux}}},
\end{split}
\end{equation}
which can be rewritten as
\begin{equation}
\begin{split}
n_a = \sigma^\rho \otimes \sigma^\chi \eta_{\mu\rho}\eta_{\nu\chi}\langle N'^{\mu\nu}_a \otimes B'_+\rangle_{\ket{\mathrm{aux}}}+\sigma^*{^\rho} \otimes \sigma^*{^\chi}\eta_{\mu\rho}\eta_{\nu\chi}\langle N'^{\mu\nu}_a \otimes B'_-\rangle_{\ket{\mathrm{aux}}}.
\end{split}    
\end{equation}
We used the relation that $\sigma^*_\rho=\pm\sigma_\rho$ and similarly for $\sigma^*_\chi$, $\sigma^{*\rho}$ and $\sigma^{*\chi}$. Using the identity that $A'_++A'_-=\mathbbm{I}$, the above equation takes the following form where the expectation values are taken with respect to the auxiliary state $\ket{\mathrm{aux}}$
 \begin{equation}\label{alphaa equation}
\begin{split}
n_a = &\sigma^\rho \otimes \sigma^\chi \eta_{\mu\rho}\eta_{\nu\chi}\Big[
\langle A'_+ N'^{\mu\nu}_a A'_+ \otimes B'_+ \rangle
+ \langle A'_+ N'^{\mu\nu}_a A'_- \otimes B'_+ \rangle+ \langle A'_- N'^{\mu\nu}_a A'_+ \otimes B'_+ \rangle
+ \langle A'_- N'^{\mu\nu}_a A'_- \otimes B'_+ \rangle
\Big]\\&+\sigma^*{^\rho} \otimes \sigma^*{^\chi}\eta_{\mu\rho}\eta_{\nu\chi}\Big[
\langle A'_+ N'^{\mu\nu}_a A'_+ \otimes B'_-\rangle
+ \langle A'_+ N'^{\mu\nu}_a A'_- \otimes B'_-\rangle+ \langle A'_- N'^{\mu\nu}_a A'_+ \otimes B'_- \rangle
+ \langle A'_- N'^{\mu\nu}_a A'_- \otimes B'_- \rangle
\Big].
\end{split}
\end{equation}
Also the state $\ket{\mathrm{aux}}$ has no support where Alice and Bob are in opposite eigenspaces, which in other words can be stated as 
\begin{equation}\label{cross terms}
A'_{\pm}\otimes B'_{\mp} \ket{\mathrm{aux}}=0.
\end{equation}
Let us consider the term $\langle A'_+ N'^{\mu\nu}_a A'_+ \otimes B'_+ \rangle$ which can be re-framed as
\begin{equation}
\begin{split}
\langle A'_+ N'^{\mu\nu}_a A'_+ \otimes B'_+ \rangle=&\operatorname{Tr}[(N'^{\mu\nu}_a\otimes \mathbbm{I})(A'_+\otimes \mathbbm{I})(\ket{\mathrm{aux}}\bra{\text{aux}})
A'_+\otimes B'_+)].
\end{split}    
\end{equation}
Using the fact that $B'_++B'_-=\mathbbm{I}$ and Eq.~\eqref{cross terms}, we can rewrite $(A'_+\otimes\mathbbm{I})\ket{\mathrm{aux}}$ as $(A'_+\otimes B'_+)\ket{\mathrm{aux}}$ and consequently, we can state that
\begin{equation}
\langle A'_+ N'^{\mu\nu}_a A'_+ \otimes B'_+ \rangle=\langle A'_+ N'^{\mu\nu}_a A'_+ \otimes \mathbbm{I}_{B'}\rangle.
\end{equation}
Similarly, we can also say that 
\begin{equation}
\langle A'_- N'^{\mu\nu}_a A'_- \otimes B'_- \rangle=\langle A'_- N'^{\mu\nu}_a A'_- \otimes \mathbbm{I}_{B'}\rangle.
\end{equation}
All remaining terms vanish because $B'_+$ and $B'_-$ are orthogonal projectors. So, finally Eq.~\eqref{alphaa equation} reduces to
\begin{equation}
\begin{split}
n_a &= \sigma^\rho \otimes \sigma^\chi \eta_{\mu\rho}\eta_{\nu\chi}
\langle A'_+ N'^{\mu\nu}_a A'_+ \otimes \mathbbm{I}_{B'} \rangle +\sigma^*{^\rho} \otimes \sigma^*{^\chi}\eta_{\mu\rho}\eta_{\nu\chi}\langle A'_- N'^{\mu\nu}_a A'_- \otimes \mathbbm{I}_{B'} \rangle
\\
&
=\sigma_\mu \otimes \sigma_\nu \text{ }\text{Tr}(N'^{\mu\nu}_a A'_+\ket{\mathrm{aux}}\!\bra{\text{aux}}_{A'}A'_+)
+\sigma^*_\mu \otimes \sigma^*_\nu \text{   }\text{Tr}(N'^{\mu\nu}_a A'_-\ket{\mathrm{aux}}\!\bra{\text{aux}}_{A'}A'_-).
\end{split}
 \end{equation}
where $\ket{\mathrm{aux}}\!\bra{\text{aux}}_{A'}=\operatorname{Tr}_{B'}\ket{\mathrm{aux}}\!\bra{\text{aux}}$. We obtain an expression analogous to that derived in the characterization of extremal POVMs on Alice's side when Bob performs Pauli measurements $\{\mathbbm{I},X,Y,Z\}$ on a partially entangled state in the supplementary section of \cite{PhysRevResearch.2.042028}.
Analogously, we can have a similar decomposition
\begin{equation}
A'_+\ket{\mathrm{aux}}\!\bra{\text{aux}}_{A'}A'_+=\sum_{c'_+} p_{c'_+}\ket{c'_+}\!\bra{c'_+},
\end{equation}
\begin{equation}
A'_-\ket{\mathrm{aux}}\!\bra{\text{aux}}_{A'}A'_-=\sum_{d'_-} p_{d'_-}\ket{d'_-}\!\bra{d'_-},
\end{equation}
where $\sum_{c'_+} p_{c'_+}+\sum_{d'_-} p_{d'_-}=1$. Following this, we obtain
\begin{equation}
    n_a=\sum p_{c'_+} N_{a|c'_+}+\sum p_{d'_-} N^*_{a|d'_-},
\end{equation}
where the POVM elements are of the form
\begin{equation}\label{38}
\begin{split}
N_{a|c'_+}=\sigma_\mu\otimes \sigma_\nu \langle c'_+|N'^{\mu\nu}_a|c'_+\rangle,\qquad
N_{a|d'_-}=\sigma_\mu\otimes \sigma_\nu \langle d'_-|N'^{\mu\nu}_a|d'_-\rangle.
\end{split}
\end{equation}
Since the POVM $\{n_a\}$ is extremal, $N_{a|c'_+}$ and $N^*_{a|d'_-}$ must correspond to $n_a$. Hence, the above Eq.~\eqref{38} for $N_{a|c'_+}$ can be restated as
\begin{equation}\label{alpha_a12}
\begin{split}
n_a&=\operatorname{Tr}_{A'}\Big[\sigma_{\mu}\otimes \sigma_\nu \otimes N'^{\mu\nu}_a\ket{c'_+}\!\bra{c'_+}\Big]
=\operatorname{Tr}_{A'}\Big[(\sigma_\mu\otimes\sigma_\nu\otimes N'^{\mu\nu}_a)(\mathbbm{I}\otimes\mathbbm{I}\otimes\ket{c'_+}\!\bra{c'_+})\Big]
=\operatorname{Tr}_{A'}\Big[N_a(\mathbbm{I}\otimes\mathbbm{I}\otimes\ket{c'_+}\!\bra{c'_+})\Big]
\end{split}
\end{equation}
and similarly,
\begin{equation}\label{alpha_a*12}
n^*_a=\operatorname{Tr}_{A'}\Big[N_a(\mathbbm{I}\otimes\mathbbm{I}\otimes\ket{d'_-}\!\bra{d'_-})\Big]
\end{equation}
From this point the argument of~\cite{PhysRevResearch.2.042028} applies
without modification. Taking $\ket{\phi'_\pm}=\tfrac{1}{\sqrt2}(\ket{e'_+}\pm
\ket{c'_+})$ with $e<c$ and the analogous families with a relative phase $i$ and with the
$A'_-$ eigenvectors, positivity of
$\operatorname{Tr}_{A'}[N_a(\mathbbm{I}\otimes\mathbbm{I}\otimes
\ket{\phi'_\pm}\!\bra{\phi'_\pm})]$ together with the rank-one property and
linear independence of the $n_a$ forces
$\operatorname{Tr}_{A'}[N_a(\mathbbm{I}\otimes\mathbbm{I}\otimes W)]=0$ for every
off-diagonal $W$ in the $A'_\pm$ eigenbases.
Similarly, the expression for $N_a$ that can satisfy all the constraints turns out to be 
\begin{equation}
N_a=n_a\otimes A'_+ +n^*_a\otimes A'_- +K_a+K^\dag_a
\end{equation}
where the off-diagonal terms are represented as 
\begin{equation}
K_a=(\mathbbm{I}\otimes\mathbbm{I} \otimes A'_+)N_a(\mathbbm{I}\otimes \mathbbm{I} \otimes A'_-).
\end{equation}
Positivity of $\bra{\phi}N_a\ket{\phi}$ for the three families of states
$\ket{\phi}$ constructed in \cite{PhysRevResearch.2.042028}, each a
superposition of a vector in the $A'_+$ sector with one in the $A'_-$ sector
built from $\ket{n_a}$, $\ket{n_a^*}$ and their orthogonal complements,
minimised over the relative phase, shows that $K_a$ must be of the form  $\ket{n_a}\!\bra{n_a^*}\otimes K_a'$ and hence, we can prove that $N_a$ is of the form 
\begin{equation}
\begin{split}
N_a=\ket{n_a}\!\bra{n_a}\otimes A'_+ +\ket{n_a^*}\!\bra{n_a^*}\otimes A'_-+\ket{n_a}\!\bra{n_a^*}\otimes K_a'+\ket{n_a^*}\!\bra{n_a}\otimes K_a'^\dagger
\end{split}    
\end{equation}
where $K'_a$ maps the $A'_-$ subspace into the $A'_+$ subspace. Positivity of $N_a$ requires 
\begin{equation}
K_a'K'^\dag_a\leq A'_+ \qquad  K_a'^\dag K'_a\leq A'_-
\end{equation}
Also, the fact that $\{N_a\}$ is valid POVM i.e., $\sum_a N_a=\mathbbm{I}$, implies that
\begin{equation}\label{POVM reducing condition}
\sum_a|n_a\rangle\langle n_a^*|\otimes K_a'=0. 
\end{equation}
This concludes the proof.
\section{Condition when $\ket{n_a}\!\bra{n_a^*}$ are linearly independent}\label{linear independence}
\begin{lemma}
Let $\{n_a\}_{a=1}^N$ be a rank-one POVM on $\mathbb{C}^4$ such that every four of the $\ket{n_a}$ span $\mathbb{C}^4$. Then, linear independence of $R_a=\ket{n
_a}\!\bra{n_a^*}$ always holds for at most $7$ outcomes but for outcomes between $8$ and $10$, linear independence must be verified for the specific POVM.
\end{lemma} 
\begin{proof}
For $7$ outcomes, the linear independence follows from the assumption that every set of 4 of the $\ket{n_a}$ is linearly independent. We can approach the problem by finding if there exists linear functionals $f$ such that if we fix an index $R_c$ and $f(R_c)\neq0$ but $f(R_a)=0$ where $a\neq c$, hence, $R_c$ cannot be a combination of the others. Now, by fixing one such index $c$, the remaining $6$ vectors can be partitioned into two subsets, each containing at most three vectors. The three vectors in each subset span a subspace of dimension at most $3$ and consequently, we can find a nonzero linear functional $L_1$ whose kernel contains this $3$-dimensional subspace. Now, since we have assumed that every set of exactly $4$ of the $\ket{n_a}$'s are always linearly independent, the vector $\ket{n_c}$ does not belong to the span. This is because if $L_1(n_c)=0$ then $n_c$ lies in the hyperplane containing the three vectors of the first subset, so those four fail to span $\mathbb{C}^4$, contradicting the hypothesis. Hence, $L_1$ does not vanish on $\ket{n_c}$ i.e., $L_1(\ket{n_a})=0$ for $a\neq c$ and $L_1(\ket{n_c})\neq 0$ where $a$ belongs to first subset of three linearly independent vectors. Similarly, we can find another nonzero linear functional $L_2$ which doesn't kill the vector $\ket{n_c}$ either  i.e., $L_2(\ket{n_a})=0$ for $a\neq c$ and $L_2(\ket{n_c})\neq 0$ where $a$ here belongs to second subset. 

Let us now define a quadratic functional $f'$ as the product of the linear functionals $L_1$ and $L_2$, which defines a linear functional $f$ on the operators $R_a$. To check linear independence, we can write the following equation
\begin{equation}
   \sum_{a=1}^{7} q_a R_a=0 \quad 
\end{equation}
Applying the linear functional $f$ we obtain,
\begin{equation}
     \sum_a q_a f(R_a)=0
\end{equation}
among which $f(R_c)\neq0$ and $f(R_a)=0$ for $a\neq c$ and hence the coefficient for the corresponding index $q_c$ must be equal to zero. Similarly we can show that all $q_a$'s must be zero and therefore, $R_a$'s must be linearly independent for $7$ outcomes. A similar argument applies to fewer than $7$ outcomes. However, for outcomes between $8$ and $10$, linear independence must be checked for a specific POVM. 
\end{proof}
An example below shows a case where a $10$-outcome POVM $\ket{n_a}\!\bra{n_a}$ is extremal, while the matrices $\ket{n_a}\!\bra{n_a^*}$ are not linearly independent. Let $\omega=e^{2\pi i/10}$  and let us define the normalised states for $a=0,\cdots,9$ as
\begin{equation} 
    \ket{n_a}=\frac{1}{2}\begin{pmatrix}
1\\
\omega^a\\
\omega^{2a}\\
\omega^{5a}
\end{pmatrix}
\end{equation}
The elements of the POVM can be defined as $\frac{2}{5}\ket{n_a}\!\bra{n_a}$ such that the elements sum up to $\mathbbm{I}$. However, it can be checked that the elements $\frac{2}{5}\ket{n_a}\!\bra{n_a^*}$ are not linearly independent. 
\section{Certifying Randomness}\label{randomness}
\begin{lemma} \label{lemma_cond_rand}
Let one party in randomness generation protocol employ any extremal rank-1 POVM $\{N_a\}$ and the other, a rank-one extremal POVM $\{M_b\}$ with at most 10 outcomes whose operators $\ket{m_b}\!\bra{m_b^*}$ are linearly independent. Then, conditioned on each outcome e of auxiliary state's measurement, if the observed correlations self-test $\ket{\psi}$ and the reference measurements, the correlation $\langle N_a \otimes M_b\rangle_e$ coincides with the corresponding reference correlation $\langle n_a \otimes m_b\rangle$.
\end{lemma}
\begin{proof}
Let the first party be called Alice and other party, Bob. From Theorem~\ref{POVM_self-test_thm}, the POVM elements of Alice $\{N_a\}$ and Bob $\{M_b\}$, can be represented as
\begin{equation}
\begin{split}
N_a=&n_a\otimes A_+'+n_a^*\otimes A_-'+\ket{n_a}\!\bra{n_a^*}\otimes K_a'+\ket{n_a^*}\!\bra{n_a}\otimes K_a'^\dag \quad\text{and}\\
M_b=&m_b\otimes B_+'+m_b^*\otimes B'_-.
\end{split}
\end{equation}
Substituting the above expressions the joint probability takes the following form (For simplicity, we denote $\ket{\psi'_{AB}}$ as $\ket{\psi'}$)  
\begin{equation}
\begin{split}
\langle N_a \otimes M_b\rangle_e=&\langle n_a \otimes m_b\rangle_{\ket{\psi'}}\langle A'_+\otimes B'_+\rangle_{\sigma_{A'B'|e}}+\langle n^*_a \otimes m_b\rangle_{\ket{\psi'}}\langle A'_-\otimes B'_+\rangle_{\sigma_{A'B'|e}}+\langle \ket{n_a}\!\bra{n_a^*} \otimes m_b\rangle_{\ket{\psi'}}\langle K'_a\otimes B'_+\rangle_{\sigma_{A'B'|e}}\\&+\langle \ket{n_a^*}\!\bra{n_a} \otimes m_b\rangle_{\ket{\psi'}}\langle K'^\dag_a\otimes B'_+\rangle_{\sigma_{A'B'|e}}+\langle n_a \otimes m^*_b\rangle_{\ket{\psi'}}\langle A'_+\otimes B'_-\rangle_{\sigma_{A'B'|e}}+\langle n^*_a \otimes m^*_b\rangle_{\ket{\psi'}}\langle A'_-\otimes B'_-\rangle_{\sigma_{A'B'|e}}\\&
+\langle \ket{n_a}\!\bra{n_a^*} \otimes m^*_b\rangle_{\ket{\psi'}}\langle K'_a\otimes B'_-\rangle_{\sigma_{A'B'|e}}
+\langle \ket{n_a^*}\!\bra{n_a} \otimes m_b^*\rangle_{\ket{\psi'}}\langle K'^\dag_a\otimes B'_-\rangle_{\sigma_{A'B'|e}}.
\end{split}
\end{equation}
The $A'_\mp\otimes B'_\pm$ terms vanish by Eq.(\ref{cross terms}); the $K'-$terms vanish because $K'_a$ maps $A'_-$ into $A'_+$ while $\sigma_{A'B'|e}$ is supported on $(A'_+B'_+)\oplus(A'_-B'_-)$; and $\langle n^* \otimes m^*\rangle = \langle n \otimes m\rangle$ for the real state $\ket{\psi'}$. Therefore, by analogous reasoning as carried out in  \cite{PhysRevResearch.2.042028} and using properties specified earlier we can  conclude that; 
\begin{equation}
    \langle N_a \otimes M_b\rangle_e=\langle n_a \otimes m_b\rangle.
\end{equation}
\end{proof}

\section{Necessary condition to obtain uniform distribution in global randomness}\label{nece_cond:global_randomness}
Alice and Bob share $\ket{\psi'_{AB}}$ (two Bell pairs). Hence, by the standard identity, we get, for each $(a,b)$
\begin{equation}\label{eq:pmax}
p(a,b) = \frac14 \tr\!\left(n_a m_b^T\right).
\end{equation}
By uniform distribution for each pair of outcomes $(a,b)$, we mean $p(a,b) = \frac{1}{N_A' M_B'}$. Summing over $b$ and using $\sum_b m_b^T=\mathbbm{I}$, we obtain $p(a)=\frac{1}{4} \text{Tr}(n_a)$ which is equal to $\frac{1}{N_A'}$ and hence
$\text{Tr}(n_a) = \frac{4}{N_A'}.$ Now, let us consider the following Hermitian and traceless effects 
\begin{equation}\label{eq:22}
X_a = n_a - \frac{1}{N_A'} I, \qquad Y_b = m_b^T - \frac{1}{M_B'} I .
\end{equation}
Since $\tr(n_a m_b^T) = 4/(N_A'M_B')$, $\tr(X_a Y_b)=0.$
Therefore $\mathcal{X} =\text{span}\{X_a\}$ and $\mathcal{Y}=\text{span}\{Y_b\}$ are orthogonal subspaces of the $15$-dimensional subspace of traceless Hermitian operators.

Since the effects $n_a$ are linearly independent and since $I\notin \mathcal{X}$; every $n_a =  X_a+ \frac{1}{N_A'} I$ lies in $\mathcal{X} + \mathbb{R} I$, so $\text{span}\{n_a\} \subseteq \mathcal{X} + \mathbb{R} I$. Hence, we can claim that
\begin{equation}
    \text{dim}(\text{span }\{n_a\})\leq \text{dim}(\mathcal{X})+1
\end{equation}
and hence 
\begin{equation}
    \text{dim}(\mathcal{X})\geq \text{dim}(\text{span} \{n_a\})-1=N_A'-1.
\end{equation}
On the other hand Eq.(\ref{eq:22}) asserts that $\sum_aX_a=0$. This nontrivial linear equation among the $N_A'$ number of operators $X_a$ leads to the fact $\text{dim}(\mathcal{X})\leq N_A'-1$ and consequently we can say that 
\begin{equation}
    \text{dim}(\mathcal{X})= N_A'-1.
\end{equation}
Similarly, $\text{dim}(\mathcal{Y})=M_B'-1$. Since they belong to orthogonal subspaces, we obtain
\begin{equation}
    (N_A' - 1) + (M_B' - 1) \le 15.
\end{equation}
\section{Global randomness}\label{Global randomness}
Let $\omega = e^{2\pi i/13}$ and let Alice and Bob share the maximally entangled state $\ket{\psi'_{AB}}$
$\in\mathbb{C}^4\otimes\mathbb{C}^4$, so that 
$p(a,b)=\tfrac14\,\tr(n_a m_b^T)$. The measurements performed on both sides can be stated as follows 

\paragraph{Alice ($N_A=4$).} A projective measurement in the computational basis,
\begin{equation}
n_a = \ket{a}\!\bra{a}, \qquad a=1,2,3,4 .
\end{equation}
Explicitly,
\begin{equation}
\begin{split}
    &n_1=\mathrm{diag}(1,0,0,0),\quad
     n_2=\mathrm{diag}(0,1,0,0),\\&
     n_3=\mathrm{diag}(0,0,1,0),\quad
     n_4=\mathrm{diag}(0,0,0,1).
\end{split}
\end{equation}

\paragraph{Bob ($M_B=13$).} Let $(r_1,r_2,r_3,r_4)=(0,1,3,9)$, which is a
$(13,4,1)$ perfect difference set modulo $13$. For $b=0,1,\dots,12$ define
\begin{equation}
\ket{\chi_b}=\frac12
\begin{pmatrix} 1\\ \omega^{b}\\ \omega^{3b}\\ \omega^{9b}\end{pmatrix},
\qquad
m_b=\frac{4}{13}\,\ket{\chi_b}\bra{\chi_b}.
\end{equation}
The entries are $(m_b)_{kl}=\tfrac1{13}\,\omega^{b(r_k-r_l)}$, that is,
\begin{equation}
m_b=\frac1{13}
\begin{pmatrix}
1 & \omega^{-b} & \omega^{-3b} & \omega^{-9b}\\
\omega^{b} & 1 & \omega^{-2b} & \omega^{-8b}\\
\omega^{3b} & \omega^{2b} & 1 & \omega^{-6b}\\
\omega^{9b} & \omega^{8b} & \omega^{6b} & 1
\end{pmatrix}.
\end{equation}
The families $\{n_a\}_{a=1}^{4}$ and $\{m_b\}_{b=0}^{12}$ are extremal POVMs with linearly independent effects, they give exactly uniform statistics $p(a,b)=1/52$, and they saturate $N_A+M_B=17$. We can easily check that they form a POVM. Each $n_a\ge0$ and $m_b\ge0$ (positive multiples of rank-one
projectors). Clearly $\sum_a n_a=\mathbbm{I}$. For Bob,
\begin{equation}
\Big(\sum_b m_b\Big)_{kl}=\frac1{13}\sum_{b=0}^{12}\omega^{b(r_k-r_l)}
=\delta_{kl},
\end{equation}
because $r_k-r_l\not\equiv0 \pmod{13}$ for $k\neq l$.

To check linear independence of the elements on both sides we suppose that $\sum_b c_b m_b=0$ with
$c_b\in\mathbb{C}$. Then $\sum_b c_b\,\omega^{bd}=0$ for every
$d\in\{r_k-r_l\}$. The difference-set property means that the twelve nonzero
differences $r_k-r_l$ are exactly $\{1,\dots,12\}$ mod $13$, each occurring
once, and $d=0$ occurs on the diagonal. Hence the discrete Fourier transform of
$(c_b)$ vanishes at all $d\in\mathbb{Z}_{13}$, so $c_b=0$ for all $b$. The
effects $\{m_b\}$ are therefore linearly independent. A POVM with rank-one
effects is extremal if and only if its effects are linearly independent, so
Bob's POVM is extremal. Alice's is a rank-one projective measurement, hence
extremal as well. POVMs employed here by Bob and Alice satisfy Lemma~\ref{lemma_cond_rand} (with the roles in the Lemma's proof exchanged). This is because Bob's operators $\ket{\chi_b}\bra{\chi_b^*}$ are linearly dependent. They provide uniform statistics with over $52$ joint outcomes, which provides
$\log_2 52 = 2+\log_2 13\approx 5.70$ bits.
\section{Local randomness}\label{local randomness}
\begin{lemma}
Suppose the correlations in Theorem \ref{theorem1} are satisfied and if Alice employs an extremal rank-one POVM
$\{n_a\}_{a=1}^{16}$, then, for every
strategy of Eve compatible with these correlations, $p(a|e) = 1/16$ for all $a$ and all
outcomes $e$ of Eve. In particular, the 16 outcomes are equiprobable, yielding $4$ bits of local randomness.
\end{lemma}
\begin{proof}
Let $\ket{\psi}$ be the state shared by Alice, Bob and Eve before the self-test, where, without loss of generality, Eve holds a purifying system $E$. Using Theorem \ref{theorem1}, there exists local unitaries $U_A$ and $U_B$ such that, $(U_A \otimes U_B\otimes\mathbbm{1}_E)\ket{\psi}=\ket{\psi'}\otimes\ket{\mathrm{aux}}$
with $\bra{\rm aux}A'\otimes B'\ket{\rm aux}=1.$  
Since Bob is not measuring, the POVM operator measured by Alice, which contains the terms $K_a',K_a'^\dagger$. They respectively map the supports of $\sigma_{A'B'|e}$, $A'_\pm\otimes B'_\pm$ into their orthogonal complements, $A'_\mp\otimes B'_\pm$. Thus the marginals of Alice  $p_e(a)=\frac{1}{16}$ for a an SIC uniform POVM. For a concrete realisation, see the SIC POVM $\frac{1}{4}\ket{n_a}\!\bra{n_a}$, where the unnormalized vectors ${\ket{n_a}}$
are the rows of 
\begin{equation}\ket{n_a}=
\begin{pmatrix}
 x  &  1 &  1 &  1 \\
 x  &  1 & -1 & -1 \\
 x  & -1 &  1 & -1 \\
 x  & -1 & -1 &  1 \\
 i  &  x &  1 & -i \\
 i  &  x & -1 &  i \\
-i  &  x &  1 &  i \\
-i  &  x & -1 & -i \\
 i  &  i &  x & -1 \\
 i  & -i &  x &  1 \\
-i  &  i &  x &  1 \\
-i  & -i &  x & -1 \\
 i  &  1 & -i &  x \\
 i  & -1 &  i &  x \\
-i  &  1 &  i &  x \\
-i  & -1 & -i &  x 
\end{pmatrix},
\end{equation}
and
\begin{equation}
x=\sqrt{2+\sqrt{5}}.
\end{equation}
Each vector is then multiplied by $\frac{1}{\sqrt{5+\sqrt{5}}}$ to satisfy normalization \cite{Bengtsson_2010}. 
The reduced state on Alice's side can be stated as 
\begin{equation}
\begin{split}
&\rho=\text{Tr}_B(\ket{\psi'}\bra{\psi'})=\frac{1}{4}
(\ket{00}\!\bra{00} + \ket{01}\!\bra{01} + \ket{10}\!\bra{10} + \ket{11}\!\bra{11}).
\end{split}
\end{equation}
We can calculate the probabilities $\operatorname{Tr}(\rho n_a)$, each of which is found to be $1/16$. Therefore, the measurement outcomes can be used to extract $4$ bits of local randomness.
\end{proof}
\section{Device-independent certification of all entangled states of local dimension four}
\label{sec:app:DIEW}
\begin{lemma}\label{lem:charlie}
Suppose the marginal correlations $p(c,a|z,x)$, $x\in\{1,\dots,7\}$, achieve $\beta_1=\beta_2=\beta_3=9$. Then there exist local unitaries $U_C$, $U_{A_0}$, an auxiliary state $\ket{aux}\in\mathcal{H}_{C'}\otimes\mathcal{H}_{A_0'}$ and a dichotomic observable $C'=C'_+-C'_-$ on $\mathcal{H}_{C'}$, with $C'_\pm$ the projectors onto its $\pm1$ eigenspaces, such that
\begin{equation}\label{eq:stateCA}
U_C\otimes U_{A_0}\ket{\psi}_{CA_0}=\ket{\psi'}\otimes\ket{aux},
\end{equation}
where $\ket{\psi'}$ is the product of the two Bell pairs and, on the support of Charlie's reduced state,
\begin{equation}\label{eq:Cproj}
U_C\,C_{c|z}\,U_C^\dagger=\Pi_{c|z}\otimes C'_+ +\Pi^*_{c|z}\otimes C'_-,
\end{equation}
for all $c$ and $z$. Moreover, $\ket{aux}=\ket{\xi_+}+\ket{\xi_-}$ with $\ket{\xi_\pm}=(C'_\pm\otimes\I)\ket{aux}$ supported on the subspace in which Alice's auxiliary flag observable $A_0'$ takes the same value $\pm1$.
\end{lemma}

\begin{proof}
Eq.~\eqref{eq:stateCA} is Theorem~\ref{theorem1}, where $\ket{\psi'}$ is the product of the two Bell pairs written as a maximally entangled state of two ququarts. By Theorems~\ref{theorem1} and \ref{Theorem2}, every real observable of Table~\ref{tab:charlie} is mapped to $\sigma\otimes\I$, while every observable containing an odd number of $Y$'s is mapped to $\sigma\otimes C'$. Since $\sigma^*=\sigma$ in the former case and $\sigma^*=-\sigma$ in the latter, both cases can be written uniformly as
\begin{equation}
U_C\,C^{(z)}_i\,U_C^\dagger=\sigma^{(z)}_i\otimes C'_+ + \big(\sigma^{(z)}_i\big)^*\otimes C'_-.
\end{equation}
As $C'_+C'_-=0$, products of such operators are again of this form. The projectors are recovered from the observables as $C_{c|z}=\frac{1}{4}(\I+c_1C^{(z)}_1)(\I+c_2C^{(z)}_2)$, which gives Eq.~\eqref{eq:Cproj}. Finally, Theorem~\ref{Theorem2} implies $(C'\otimes\I)\ket{aux}=(\I\otimes A_0')\ket{aux}$, hence $(C'_\pm\otimes A'_{0,\mp})\ket{aux}=0$, which proves the last statement.
\end{proof}

The reference projectors form a tomographically complete set.

\begin{lemma}\label{lem:tomo}
The $24$ projectors $\{\Pi_{c|z}\}$ span the space of all operators on $\mathbb{C}^4$. In particular, every Hermitian operator $W$ on $\mathbb{C}^4\otimes\mathbb{C}^4$ can be written as
\begin{equation}\label{eq:Wdecomp}
W=\sum_{c,d}\sum_{z,w=1}^{6}\omega^{zw}_{cd}\;\Pi_{c|z}\otimes\Pi_{d|w},\qquad \omega^{zw}_{cd}\in\mathbb{R}.
\end{equation}
\end{lemma}

\begin{proof}
For fixed $z$, the four projectors in Eq.~\eqref{eq:refproj} span $\{\I,\sigma^{(z)}_1,\sigma^{(z)}_2,\sigma^{(z)}_1\sigma^{(z)}_2\}$. By Table~\ref{tab:charlie}, the six contexts contain all fifteen nontrivial two-qubit Pauli observables, which together with $\I$ form a basis of $\mathcal{L}(\mathbb{C}^4)$. Since the $\Pi_{c|z}$ are Hermitian, their real span is the space of Hermitian operators, and the same holds for the tensor products in Eq.~\eqref{eq:Wdecomp}.
\end{proof}
\subsubsection{Steered states}
Using $\tr_C[(X\otimes\I)\ket{\psi'}\!\bra{\psi'}]=\frac{1}{4}X^{T}$ together with Lemma~\ref{lem:charlie}, the (sub-normalised) state that Alice holds in $\mathcal{H}_{A_0}$ when Charlie obtains outcome $c$ for input $z$ is
\begin{equation}\label{eq:steered}
\tau_{c|z}=\frac{1}{4}\,U_{A_0}^\dagger\Big[\Pi^{T}_{c|z}\otimes\varrho_+ +\Pi_{c|z}\otimes\varrho_-\Big]U_{A_0},
\end{equation}
where $\varrho_\pm=\tr_{C'}\big[(C'_\pm\otimes\I)\ket{aux}\!\bra{aux}\big]\geq0$, $\tr\varrho_++\tr\varrho_-=1$, and we used $(\Pi^*_{c|z})^T=\Pi^\dagger_{c|z}=\Pi_{c|z}$. Thus, conditioned on Charlie's input and outcome, Alice receives either the reference state $\Pi^T_{c|z}$ or its transpose, with unknown probabilities $\tr\varrho_\pm$ that do not depend on $(c,z)$. Bob's steered states $\tau_{d|w}$ have the same form with an auxiliary decomposition $\varrho'_\pm$. Crucially, a single flag decides the transposition of the \emph{whole} four-dimensional steered state, because the real observable $Y\otimes Y$ is self-tested without any auxiliary operator (Theorem~\ref{theorem1}). If instead the two qubits could be transposed independently, the uncertainty would correspond to a partial transposition, which does not preserve positivity and could lead to false-positive detection~\cite{Bowles2018PRA}.
\subsubsection{Proof of Theorem~\ref{thm:DIEW}}
\emph{Separable states.} Since $\mathcal{I}$ is linear in $\rho_{AB}$, it suffices to consider product states $\rho_{AB}=\sigma_A\otimes\sigma_B$. Inserting the steered states \eqref{eq:steered} into Eq.~\eqref{eq:netcorr} gives
\begin{equation}
p(c,+,+,d|z,\star,\star,w)=\sum_{j,k=\pm}\tr\Big[\big(\Pi^{(j)}_{c|z}\otimes\Pi^{(k)}_{d|w}\big)\big(E_j\otimes F_k\big)\Big],
\end{equation}
where $\Pi^{(+)}:=\Pi^{T}$, $\Pi^{(-)}:=\Pi$, and
\begin{equation}
E_j=\frac{1}{4}\tr_{A_0'A}\Big[\widetilde{M}\,\big(\I_4\otimes\varrho_j\otimes\sigma_A\big)\Big],\nonumber\qquad
F_k=\frac{1}{4}\tr_{BB_0'}\Big[\widetilde{N}\,\big(\sigma_B\otimes\I_4\otimes\varrho'_k\big)\Big],
\end{equation}
with $\widetilde{M}=U_{A_0}M^{A_0A}_{+|\star}U_{A_0}^\dagger$ and $\widetilde{N}=U_{B_0}N^{BB_0}_{+|\star}U_{B_0}^\dagger$. The operators $E_j$ and $F_k$ are positive semidefinite on $\mathbb{C}^4$, since they are obtained by applying completely positive maps to positive operators. Using $\tr(X^TY)=\tr(XY^T)$ and Eq.~\eqref{eq:Wdecomp},
\begin{equation}
\mathcal{I}=\sum_{j,k=\pm}\tr\Big[W\big(E^{(j)}_j\otimes F^{(k)}_k\big)\Big]\geq0,
\end{equation}
where $E^{(+)}=E^T$ and $E^{(-)}=E$. The inequality holds because $E^{(j)}_j\otimes F^{(k)}_k$ is a positive product operator, i.e., an unnormalised separable state, and $W$ is an entanglement witness. Note that the transposition uncertainty is mapped onto local (full) transpositions of $\sigma_A$ and $\sigma_B$, which preserve separability.

\emph{Entangled states.} Let the sources prepare $\rho_{CA_0}=\rho_{B_0D}=\ket{\psi'}\!\bra{\psi'}$, where $\ket{\psi'}$ is the maximally entangled ququart state. Let Charlie, Daisy, Alice and Bob use the ideal strategy of Theorems~\ref{theorem1} and \ref{Theorem2}
in the rounds $x,y\in\{1,\dots,7\}$, and let $M^{A_0A}_{+|\star}=N^{BB_0}_{+|\star}=\ket{\psi'}\!\bra{\psi'}$. Then step (ii) holds, $\varrho_-=\varrho'_-=0$, and a direct calculation gives
\begin{equation}\label{eq:honest}
p(c,+,+,d|z,\star,\star,w)=\frac{1}{256}\tr\big[(\Pi_{c|z}\otimes\Pi_{d|w})\,\rho_{AB}\big],
\end{equation}
so that $\mathcal{I}=\tr(W\rho_{AB})/256<0$. Any state of local dimension $d<4$ is embedded into $\mathbb{C}^4\otimes\mathbb{C}^4$, which preserves (non-)separability.

\emph{Example.} Consider the two-ququart isotropic state $\rho_p=p\ket{\psi'}\!\bra{\psi'}+(1-p)\I/16$, which is entangled if and only if $p>1/5$. With the witness $W=\I/4-\ket{\psi'}\!\bra{\psi'}$, which satisfies $\tr(W\sigma)\geq0$ for all separable $\sigma$ since $|\braket{\psi'|\alpha\beta}|^2\leq1/4$ for all product vectors, the honest strategy gives
\begin{equation}
\mathcal{I}=\frac{1}{256}\Big(\frac{3}{16}-\frac{15}{16}\,p\Big),
\end{equation}
which is negative precisely for $p>1/5$. Thus the entanglement of every entangled isotropic state is certified, including the range of $p$ for which $\rho_p$ admits a local hidden-variable model in the standard Bell scenario.

It is instructive to compare the present protocol with the parallel version ($n=2$) of the protocol of Ref.~\cite{Bowles2018PRA}. There, Charlie has $3^2=9$ inputs, while Alice has $6^2=36$ inputs for the parallel triple-CHSH test, one additional Bell-state measurement on her two qubits to align the $\pm\sigma_y$ ambiguities of the two qubits, and the input $\star$. In our protocol Charlie has $6$ inputs and Alice has $7+1$ inputs; all self-testing correlations are fully nonlocal ($\pm1$); and no alignment measurement is needed, since the single global flag $C'$ is a consequence of the Peres--Mermin structure itself.

The above statements assume the maximal values $\beta_1=\beta_2=\beta_3=9$. Following Ref.~\cite{Bowles2018PRA}, if Eqs.~\eqref{eq:stateCA} and \eqref{eq:Cproj} hold up to an error $\theta$ in the $\ell_2$ norm, the steered states \eqref{eq:steered} are modified by operators of trace norm $O(\theta)$, and the separable bound becomes $\mathcal{I}\geq-O(\theta)$. A robust version of the present protocol therefore follows from robust versions of Theorems~\ref{theorem1} and \ref{Theorem2}; robust self-tests of the magic-square correlations are known for the real observables~\cite{Coladangelo2017}, whereas a robust version of Theorem~\ref{Theorem2} remains to be established.
\end{document}